\documentclass[journal ]{new-aiaa}
\usepackage[utf8]{inputenc}
\usepackage{textcomp}

\usepackage{hyperref}
\usepackage{algorithm}
\usepackage{algpseudocode}
\usepackage{graphicx}
\usepackage{amsmath}
\usepackage[version=4]{mhchem}
\usepackage{siunitx}
\usepackage{longtable,tabularx}
\usepackage{array,booktabs}
\newcolumntype{C}[1]{>{\centering\arraybackslash}p{#1}}
\title{Ambiguity-Free Geometric Approach to Deep Space Navigation Using Angles-Only Measurements}

\author{Sungmoon Choi\footnote{Ph.D. Candidate, Department of Aerospace Engineering; sunmoon@iastate.edu. Student Member AIAA (Corresponding Author). Presented as Paper 2024-0512 (A geometric approach to deep space navigation using angles-only measurements) at the AIAA SciTech Forum, Orlando, FL, January 8-12, 2024.},
Aimar Negrete\footnote{Ph.D. Candidate, Department of Aerospace Engineering. Student Member AIAA.}, Ossama Abdelkhalik\footnote{Professor, Vance D. Coffman Faculty Chair, Department of Aerospace Engineering. Senior Member AIAA.},
Simone Servadio\footnote{Assistant Professor, Department of Aerospace Engineering. Member AIAA.}}
\affil{Iowa State University, Ames, Iowa, 50011}
 
\author {David D. Lee\footnote{Assistant Professor, Department of Mechanical and Aerospace Engineering. Member AIAA}}
\affil{California State University, Long Beach, CA 90840}

\begin{document}

\begin{center}
{\footnotesize
Copyright \textcopyright{} 2026 by the American Institute of Aeronautics and Astronautics, Inc. All rights reserved.\\
Published in \textit{Journal of Guidance, Control, and Dynamics}, Vol. 49, No. 9, September 2026.\\
\url{https://doi.org/10.2514/1.G009699}
}
\end{center}

\maketitle

\begin{abstract}

This paper presents a method for simultaneous deep-space navigation and attitude determination using angles-only measurements. Using planetary ephemerides and observations of three known celestial bodies in the spacecraft body frame, a geometric construction is developed to derive an equation for the spacecraft’s distance to one body. The derivative of the associated zero-finding function is obtained for Newton’s method, which enables efficient equation solving. A sign ambiguity arises in the process, yielding nine possible combinations; a resolution strategy is proposed to identify the correct solution. Once the distance is determined, the spacecraft’s position is triangulated in the inertial frame, after which any attitude determination algorithm can be applied using the body measurements. The method eliminates the need for matrix inversions and employs a computationally efficient Newton iteration, making it suitable for on-board navigation. Numerical examples, simulating measurements of the Sun and two additional celestial bodies, demonstrate the proposed approach, and an accuracy analysis is conducted considering measurement uncertainties.

\end{abstract}

\section{Introduction}

Onboard orbit determination enables spacecraft to perform autonomous navigation with minimal reliance on ground-based tracking. Traditionally, deep space missions depend on facilities such as NASA’s Deep Space Network (DSN), which provides both communication and navigation support. However, the increasing number of missions has led to oversubscription of the DSN, with antenna requests often exceeding available capacity by 20–40\% \cite{johnston2020scheduling}. Furthermore, operating through these ground stations represents a significant portion of mission costs. With the rapid growth of CubeSat and other small spacecraft technologies, the number of deep space missions continues to rise \cite{walker2018deep}, further limiting ground-based navigation resources. As a result, incorporating onboard orbit determination is becoming essential for lowering costs and improving spacecraft autonomy in deep space operations.

Autonomous navigation is critical in several types of scenarios and missions such as asteroid sample return \cite{lorenz2017lessons}, autonomous landing at Mars \cite{johnson2016design} and Moon \cite{li2016guidance}, impact missions to comets \cite{mastrodemos2005autonomous}, formation flying \cite{long2015navigation}, and rendezvous scenarios \cite{friend2008orbital, d2013noncooperative, gaias2018flight} have all been studied extensively. More recently, optical-only autonomous navigation has been evaluated in a variety of contexts. The feasibility of using asteroid observations for optical navigation across the solar system has been analyzed, extending the Deep Space 1 approach and demonstrating the potential for independent position estimation during cruise \cite{broschart2019kinematic}. Similarly, investigations in the Earth–Moon system have shown that optical navigation with lunar landmarks, the Moon’s center, artificial satellites, and asteroids can provide reliable state estimation in cislunar space \cite{bradley2020cislunar}. Together, these studies highlight the growing role of optical-based autonomous navigation as a complement or backup to traditional ground-based radiometric tracking. These advances illustrate the diversity of autonomous navigation strategies being explored. To better understand how such techniques have been implemented in practice, it is useful to consider several representative mission demonstrations.

The Deep Space 1 mission in 1998 was among the first spacecraft to demonstrate an onboard orbit determination system, known as AutoNav \cite{bhaskaran2000deep, riedel2000using}, which established spacecraft attitude using star trackers and then processed multiple inertial line-of-sight (LOS) observations of asteroids through a least-squares filter to estimate position in inertial space from the intersections of LOS vectors, with further details in Ref. \cite{bhaskaran2012autonomous}. Later, a preliminary mission concept study for ESA’s Miniaturised Asteroid Remote Geophysical Observer (M-ARGO; not flight-demonstrated) investigated planetary LOS-based navigation for CubeSats, aiming to compare onboard solutions with ground-based radiometric tracking and showing in simulation that triangulation with low-cost CubeSat-grade cameras can achieve position accuracies on the order of 1000 km \cite{franzese2021deep}. As a different technique, X-ray pulsar navigation has been proposed as a complementary technique, exploiting the timing properties of pulsars to derive time and position estimates, although this method requires prior knowledge of the spacecraft’s inertial attitude to be applied effectively \cite{sheikh2006spacecraft}.

A common thread across these approaches is the reliance on accurate attitude knowledge, since line-of-sight measurements to celestial bodies must be expressed in an inertial frame to enable navigation. In the general attitude determination problem, weighted measurements obtained in the spacecraft body frame are compared against their inertial-frame representations, and the direction cosine matrix (DCM) that minimizes the quadratic loss between them is sought. This well-known problem, referred to as Wahba’s problem \cite{wahba1965least}, can be solved through various algorithms such as the q-method, TRIAD, or SVD-based approaches \cite{markley1988attitude}. Typical attitude sensors include star trackers, Sun sensors, and planet trackers. For star trackers, the effect of spacecraft position within the solar system is negligible because the stars are effectively fixed at interstellar distances. However, when measurements of the Sun or planets are used, the spacecraft’s inertial position must also be known to represent these vectors correctly in the inertial frame. In practice, most deep-space missions rely on star trackers for attitude knowledge, after which line-of-sight measurements of celestial bodies can be exploited for navigation. With a known attitude, simple geometric constructions allow spacecraft position to be estimated when two planets and the Sun are visible simultaneously \cite{raymond2015interplanetary, franzese2021deep, andreis2022onboard}. Even with only one planet and the Sun in view, initial orbit determination remains possible \cite{raymond2015interplanetary}, and incorporating light-time effects further improves estimation accuracy \cite{raymond2015interplanetary, andreis2022onboard}.

Building on these foundations, most prior navigation approaches have relied heavily on star tracker–based attitude determination as a prerequisite.
In contrast, this study introduces a new method for simultaneous attitude determination and deep-space navigation using angles-only measurements. The approach provides an alternative when star tracker data are not available; it can also be combined with star tracker data within a filter to further improve attitude accuracy. 
Moreover, because star-tracker attitude is star-referenced whereas the proposed method is planet-/camera-referenced, it provides an independent attitude reference for validation and robustness. The method can also serve as a coarse initializer that narrows the star-identification search space, potentially reducing matching time and aiding rapid reacquisition after loss-of-lock. The proposed angles-only approach is therefore valuable as: (i) a backup attitude/position capability, (ii) an independent consistency check that can run in parallel with a primary navigation/attitude filter, (iii) an initializer that provides a coarse attitude/orbit estimate to support safe-mode recovery when prior knowledge is limited, and (iv) a solution for resource-constrained or low-cost spacecraft, such as smallsats and cubesats, where star trackers may be unavailable. Furthermore, the proposed algorithm can be implemented at no additionally cost when a start tracker is already onboard.

The method relies on observations of three celestial bodies in the spacecraft body frame, from which inter-body angles are measured. Since the inertial positions of these bodies are known a priori from ephemerides, planar and spherical trigonometric relationships can be established. The navigation problem is then formulated as a root-finding problem to determine the spacecraft’s distance relative to one of the observed bodies. Once the distance is obtained, both the inertial position and attitude of the spacecraft can be computed. One root finding step in this method is carried out using Newton's method; to do that in a computationally efficient way, the first order derivative is derived analytically. This makes the solution suitable for onboard implementation. Several sign ambiguities arise during the geometric construction; strategies are presented to resolve each of these ambiguities in turn.


The remainder of this paper is organized as follows. Section II presents the geometric construction, and Section III outlines the solution method. Section IV analyzes the ambiguity problem, while Section V introduces the ambiguity-free solution. Section VI describes the calculation of the inertial position, and Section VII demonstrates the proposed method through three numerical examples, each corresponding to a different sign ambiguity case.

\section{Geometric Construction}

\begin{figure}[hbtp]
    \centering
    \includegraphics[width=3.25in]{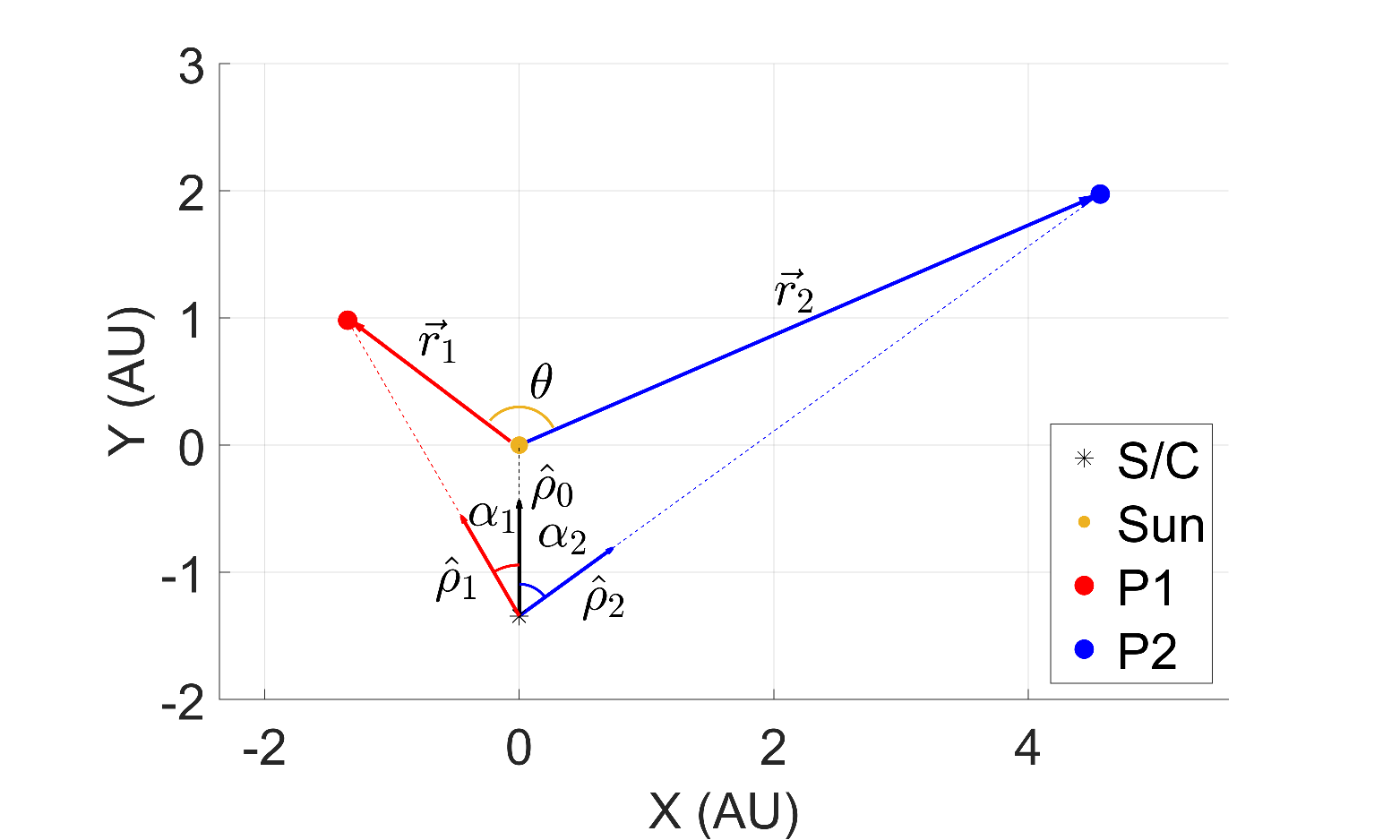}
    \caption{An example geometry of the Sun-Mars-Jupiter system ($P_0, P_1$ and $P_2$)}
    \label{Fig:geometry}
\end{figure}

As a representative example, Mars, Jupiter, and the Sun are selected, with the coordinate system defined in a Sun-centered frame. The proposed method, however, is general and can be applied to any three celestial bodies that are not colinear at the time of measurement. In this formulation, the Sun is taken as $P_0$ and placed at the origin. Rather than fixing another object, the coordinate frame can be shifted as needed. If the position vectors of the celestial bodies from $P_0$ to $P_1$ and $P_2$ are known in advance from ephemerides, the method can be directly applied. An illustrative example of this geometry is shown in Fig.~\ref{Fig:geometry}, where a spacecraft is positioned at an arbitrary location in the Solar System.

Since the position vectors from the Sun to $P_1$ and $P_2$ are known, the angle $\theta$ between $P_1$, the Sun, and $P_2$ can be computed using the inner product:

\begin{equation} \label{eq:theta}
    \begin{aligned}
        \theta = \text{cos}^{-1} (\hat{r}_1 \cdot \hat{r}_2)
    \end{aligned}
\end{equation}

\noindent
where $\hat{r}_1$ and $\hat{r}_2$ are the unit vectors corresponding to $\vec{r}_1$ and $\vec{r}_2$. The spacecraft measures the directions to the three bodies in its body frame, as shown in the figure. From these measurements, three unit vectors can be obtained: spacecraft to the Sun ($\hat{\rho}_0$), spacecraft to $P_1$ ($\hat{\rho}_1$), and spacecraft to $P_2$ ($\hat{\rho}_2$). Using these vectors, two angles can be defined as follows:

\begin{equation} \label{eq:alpha}
    \begin{aligned}
        \alpha_1 = \cos^{-1} (\hat{\rho}_0 \cdot \hat{\rho}_1) \\
        \alpha_2 = \cos^{-1} (\hat{\rho}_0 \cdot \hat{\rho}_2)
    \end{aligned}
\end{equation}

\noindent
The Sun does not need to be imaged in the same camera field of view (FoV); only a Sun-line measurement is required, which can be provided by a dedicated Sun sensor. Alternatively, two cameras can be used when their relative alignment is known, so that the required bodies need not lie within a single camera FoV.

Two planes can also be defined: one containing the spacecraft, the Sun, and $P_1$, and the other containing the spacecraft, the Sun, and $P_2$. These planes intersect along the spacecraft–Sun line in the body frame. There is no requirement that the geometry be coplanar. The normal vectors to these planes can then be determined from the measurements as:

\begin{equation} \label{eq:nvec}
    \begin{aligned}
        \hat{n}_1 = \frac{\hat{\rho}_0 \times \hat{\rho}_1}{||\hat{\rho}_0 \times \hat{\rho}_1||}\\
        \hat{n}_2 = \frac{\hat{\rho}_0 \times \hat{\rho}_2}{||\hat{\rho}_0 \times \hat{\rho}_2||}
    \end{aligned}
\end{equation}

\noindent
The angle between the two planes is obtained from the inner product of their normal vectors, and is defined as:

\begin{equation} \label{eq:B}
    \begin{aligned}
        B = \cos^{-1} (\hat{n}_1 \cdot \hat{n}_2)
    \end{aligned}
\end{equation}

\noindent
Using this information, the objective is to compute the distance from the spacecraft to the Sun.

\section{Solution Method}

\begin{figure}[hbtp]
    \centering
    \includegraphics[width=3.25in]{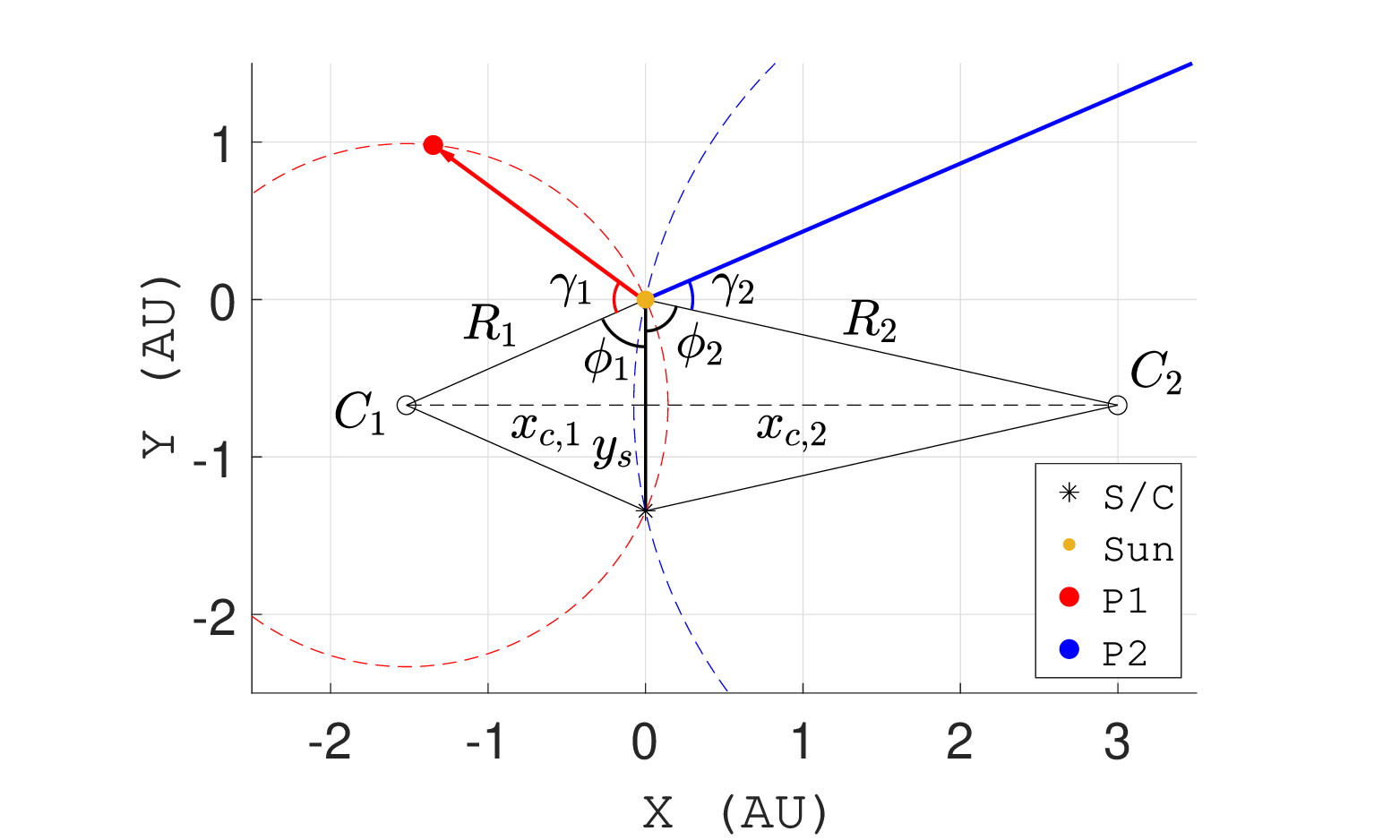}
    \caption{Circumcircles of the spacecraft-Sun-$P_1$ and spacecraft-Sun-$P_2$ projected onto the XY plane, as they are not co-planar}
    \label{Fig:loci}
\end{figure}

The distance from the spacecraft to the Sun ($y_s$) is illustrated in Fig.~\ref{Fig:loci}. Here, Fig.~\ref{Fig:loci} illustrates the configuration as a projection onto the XY plane for visualization; the bodies are not assumed to be coplanar in the full 3D geometry. To compute this distance, we consider the circumcircles defined by the spacecraft–Sun–$P_1$ and spacecraft–Sun–$P_2$ configurations, represented by the red and blue circles in Fig.~\ref{Fig:loci}, respectively. The centers of these circumcircles are denoted by $C_1$ and $C_2$, and their orthogonal distances to the spacecraft-Sun line are expressed as $x_{c,1}$ and $x_{c,2}$. Using the measured angles $\alpha_1$ and $\alpha_2$, together with the distances $r_1$ and $r_2$ obtained from the ephemeris, the radius of the circumcircle passing through the three points can be computed via the law of sines.

\begin{equation} \label{eq:r1r2}
    \begin{aligned}
        R_1 = \frac{r_1}{2 \sin \alpha_1} = \frac{r_1}{2 \sqrt{1-\cos^2 \alpha_1}} \\
        R_2 = \frac{r_2}{2 \sin \alpha_2} = \frac{r_2}{2 \sqrt{1-\cos^2 \alpha_2}}
    \end{aligned}
\end{equation}

Note that the two circles are not coplanar. However, since no out-of-plane angles are considered in the current analysis, they can be treated as if they lie in the same plane. Because both circles share the spacecraft–Sun distance on their respective planes, the $C_1$–$C_2$ line bisects the spacecraft–Sun line. Applying the Pythagorean theorem to these triangles yields the following relations:

\begin{equation} \label{eq:xc12}
    \begin{aligned}
        y_s = 2\sqrt{R_1^2 -x^2_{c, 1}} \\
        R_1^2 -x^2_{c, 1} = R_2^2 -x^2_{c, 2}
    \end{aligned}
\end{equation}

Two additional angles are newly introduced in the $P_1$ circumcircle: the $C_1$–Sun–spacecraft angle, denoted $\phi_1$, and the $C_1$–Sun–$P_1$ angle, denoted $\gamma_1$. Analogous angles can be defined in the $P_2$ circumcircle. These angles, together with the relevant distances, are illustrated in Fig.~\ref{Fig:loci}.

From this figure, several trigonometric relations can immediately be drawn for $\phi_1$ and $\phi_2$.

\begin{equation} \label{eq:phi}
    \begin{aligned}
        \sin \phi_1 = \frac{x_{c, 1}}{R_1}, \; \sin \phi_2 = \frac{x_{c, 2}}{R_2} \\ 
        \cos \phi_1 = \frac{y_s}{2R_1}, \; \cos \phi_2 = \frac{y_s}{2R_2}
    \end{aligned}
\end{equation}

\noindent
For $\gamma_1$, the Sun–$C_1$ line can be extended to the opposite side of the circumcircle, forming a diameter. By Thales’ theorem, the point at the end of this diameter, together with the Sun and $P_1$, defines a right triangle, with the diameter as the hypotenuse. This allows additional trigonometric relations for the angle $\gamma_1$ to be derived.

\begin{equation} \label{eq:gamma1}
    \begin{aligned}
        \cos \gamma_1 = \frac{r_1} {2R_1}, \; \sin \gamma_1 = \frac{\sqrt{4R^2_1-r^2_1}}{2R_1}
    \end{aligned}
\end{equation}

\noindent
Similarly, by considering the geometry of the spacecraft–Sun–$P_2$ configuration, we can obtain the expression for $\gamma_2$.

\begin{equation} \label{eq:gamma2}
    \begin{aligned}
        \cos \gamma_2 = \frac{r_2} {2R_2}, \; \sin \gamma_2 = \frac{\sqrt{4R^2_2-r^2_2}}{2R_2}
    \end{aligned}
\end{equation}

\begin{figure}[hbtp]
    \centering
    \includegraphics[width=3.25in]{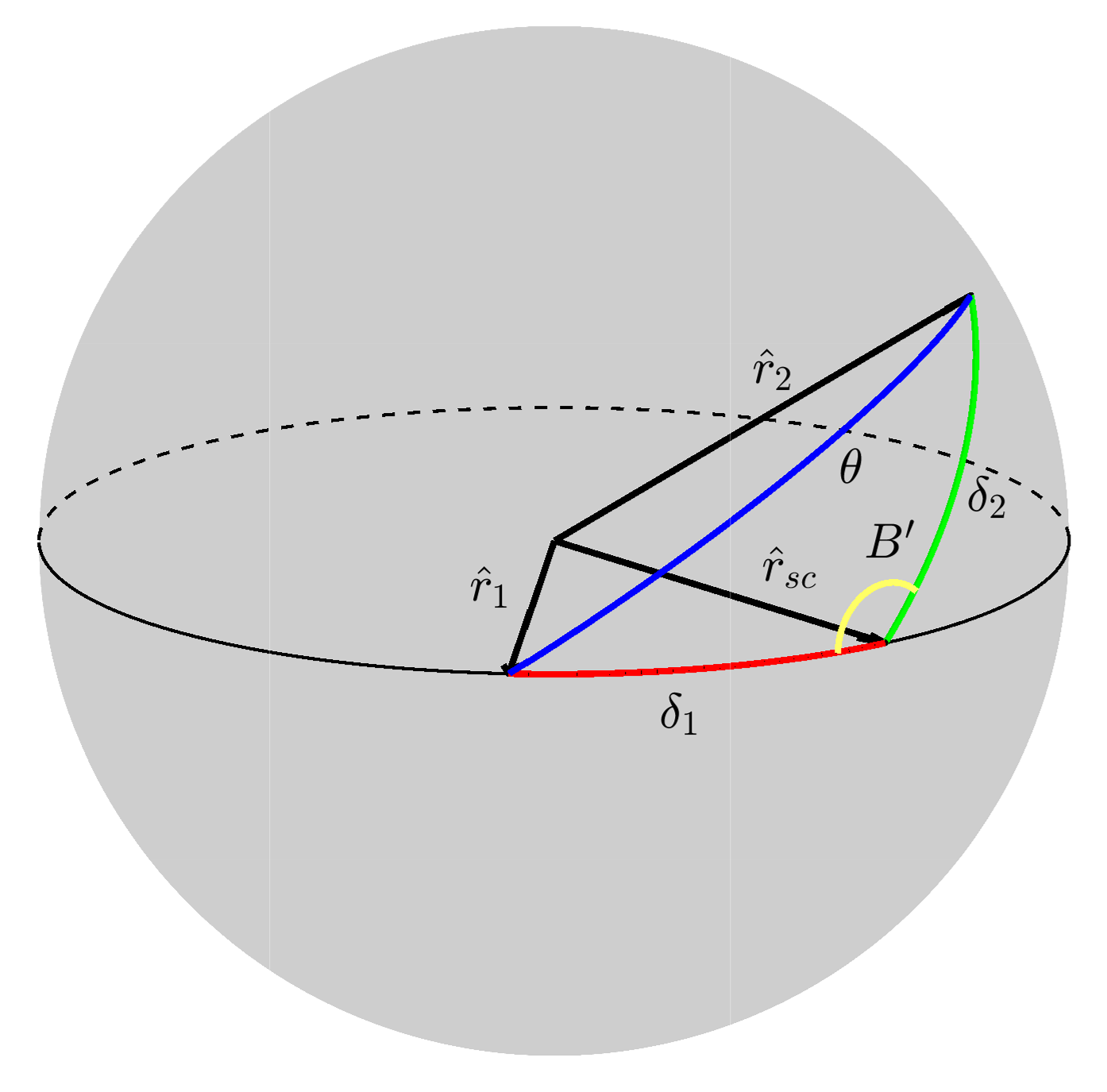}
    \caption{Spherical Geometry around Sun}
    \label{Fig:sphe}
\end{figure}

A final constraint is imposed on the problem based on the angle between the two planes ($B$) defined in Eq.~\eqref{eq:B}. 
Here, a non-collinear configuration is assumed. Accordingly, $B \notin \{0^\circ,180^\circ\}$ so that the two planes are well-defined. When $B$ is close to $0^\circ$ or $180^\circ$, the geometry becomes ill-conditioned and the solution can be numerically unstable.
Consider the spherical triangle shown in Fig.~\ref{Fig:sphe}. The three unit vectors represent the directions from the Sun to $P_1$, $P_2$, and the spacecraft, respectively. The arc lengths $\delta_1 = \phi_1 + \gamma_1$ and $\delta_2 = \phi_2 + \gamma_2$ are determined from the previous derivation of the $P_1$ and $P_2$ loci. The interior angle between the two planes is given by $B' = \pi - B$, which provides sufficient information to solve for the third arc, $\theta'$, expressed as a function of the distance between the spacecraft and the Sun, $y_s$. 
Note that $\theta$ denotes the inter-body angle introduced in Fig.~\ref {Fig:geometry}, whereas $\theta'$ is the corresponding third arc in the spherical-triangle construction of Fig.~\ref{Fig:sphe}.
Applying the spherical law of cosines:
\begin{equation} \label{eq:thetaP}
    \begin{aligned}
        \cos \theta' = \cos \delta_1 \cos \delta_2 + \sin \delta_1 \sin \delta_2 \cos B'
    \end{aligned}
\end{equation}

\noindent
With this new information, Eq.~\eqref{eq:thetaP} can be rearranged by substituting the expression from Eq.~\eqref{eq:B},

\begin{equation} \label{eq:goal}
    \begin{aligned}
        \frac{\vec{r}_1 \cdot \vec{r}_2} {r_1 r_2} = \cos \delta_1 \cos \delta_2 - \hat{n}_1^T \cdot \hat{n}_2 \sin \delta_1 \sin \delta_2
    \end{aligned}
\end{equation}

\noindent
where the trigonometric identity $\cos(\pi - B) = -\cos B$ is applied. Equation~\eqref{eq:goal} then provides a means of solving for the distance between the spacecraft and the Sun. For the correct value of $y_s$, the corresponding angles $\delta_1$ and $\delta_2$ satisfy the condition $\cos \theta = \cos \theta'$.

Since both $\delta_1$ and $\delta_2$ are expressed as sums of angles, the corresponding trigonometric addition identities can be applied. In particular, for the sine function:

\begin{equation} \label{eq:sin_del}
    \begin{aligned}
        \sin \delta_1 = \sin (\phi_1 + \gamma_1) = \sin \phi_1 \cos \gamma_1 + \cos \phi_1 \sin \gamma_1 \\
        \sin \delta_2 = \sin (\phi_2 + \gamma_2) = \sin \phi_2 \cos \gamma_2 + \cos \phi_2 \sin \gamma_2
    \end{aligned}
\end{equation}

\noindent
and for cosine:

\begin{equation} \label{eq:cos_del}
    \begin{aligned}
        \cos \delta_1 = \cos (\phi_1 + \gamma_1) = \cos \phi_1 \cos \gamma_1 - \sin \phi_1 \sin \gamma_1 \\
        \cos \delta_2 = \cos (\phi_2 + \gamma_2) = \cos \phi_2 \cos \gamma_2 - \sin \phi_2 \sin \gamma_2
    \end{aligned}
\end{equation}

\noindent
These quantities are expressed in terms of the circumcircle radii, the position of the Sun relative to the spacecraft ($y_s$), and other known parameters from Eqs.~\eqref{eq:xc12}, \eqref{eq:phi}, \eqref{eq:gamma1}, and \eqref{eq:gamma2}. Substitution of these expressions into Eq.~\eqref{eq:sin_del} yields:

\begin{equation} \label{eq:sin_del2}
    \begin{aligned}
        \sin \delta_1 &= \sin (\phi_1 + \gamma_1) = \frac{r_1 \sqrt{4R_1^2 -y_s^2} + y_s \sqrt{4R^2_1 - r^2_1}}{4R^2_1} \\
        \sin \delta_2 &= \sin (\phi_2 + \gamma_2) = \frac{r_2 \sqrt{4R_2^2 -y_s^2} + y_s \sqrt{4R^2_2 - r^2_2}}{4R^2_2}
    \end{aligned}
\end{equation}

\noindent
and into Eq. \eqref{eq:cos_del} yields:

\begin{equation} \label{eq:cos_del2}
    \begin{aligned}
        \cos \delta_1 &= \cos (\phi_1 + \gamma_1) = \frac{y_s r_1 - \sqrt{4R^2_1-y_s^2} \sqrt{4R^2_1 - r^2_1}}{4R^2_1} \\
        \cos \delta_2 &= \cos (\phi_2 + \gamma_2) = \frac{y_s r_2 - \sqrt{4R^2_2-y_s^2} \sqrt{4R^2_2 - r^2_2}}{4R^2_2}
    \end{aligned}
\end{equation}

\noindent
From these equations, the diameters of the circumcircles, $2R_1$ and $2R_2$, are always larger than $y_s$, $r_1$, and $r_2$, ensuring that the square root term remains real. Substituting these values back into Eq.~\eqref{eq:goal} yields the final equation, which is a function of $y_s$.

\begin{equation} \label{eq:final}
    \begin{aligned}
        \frac{\vec{r}_1 \cdot \vec{r}_2} {r_1 r_2} &= \left(\frac{y_s r_1 - \sqrt{4R^2_1-y_s^2} \sqrt{4R^2_1 - r^2_1}}{4R^2_1}\right)\left(\frac{y_s r_2 - \sqrt{4R^2_2-y_s^2} \sqrt{4R^2_2 - r^2_2}}{4R^2_2}\right) \\
        &- \left(\frac{r_1 \sqrt{4R^2_1-y_s^2} + y_s \sqrt{4R^2_1 - r^2_1}}{4R^2_1}\right) \left(\frac{r_2 \sqrt{4R^2_2-y_s^2} + y_s \sqrt{4R^2_2 - r^2_2}}{4R^2_2}\right) \cdot \hat{n}_1 \hat{n}_2
    \end{aligned}
\end{equation}

\noindent
The above equation can be rearranged as follows:

\begin{equation} \label{eq:fys}
    \begin{aligned}
        f(y_s) = P_1(y_s)P_2(y_s) - Q_1(y_s)Q_2(y_s) \cdot \hat{n}_1 \hat{n}_2 - C 
    \end{aligned}
\end{equation}

\noindent
where $P_1(y_s), P_2(y_s), Q_1(y_s), Q_2(y_s)$ and $C$ are

\begin{equation} \label{eq:PQC}
    \begin{aligned}
        P_1(y_s) &= y_s r_1 - \sqrt{4R^2_1-y_s^2} \sqrt{4R^2_1 - r^2_1}\\
        P_2(y_s) &= y_s r_2 - \sqrt{4R^2_2-y_s^2} \sqrt{4R^2_2 - r^2_2}\\
        Q_1(y_s) &= r_1 \sqrt{4R^2_1-y_s^2} + y_s \sqrt{4R^2_1 - r^2_1}\\
        Q_2(y_s) &= r_2 \sqrt{4R^2_2-y_s^2} + y_s \sqrt{4R^2_2 - r^2_2}\\
        C        &= \frac{\vec{r}_1 \cdot \vec{r}_2} {r_1 r_2} \left( 16R_1^2R_2^2 \right)
    \end{aligned}
\end{equation}

By solving the root-finding problem $f(y_s) = 0$ in Eq.~\eqref{eq:fys}, the value of $y_s$ that satisfies the given geometry and measurements can be determined. Once the value of $y_s$ is known, the spacecraft's inertial position can be determined.

\section{Ambiguity Analysis}

The procedure described above is applicable only when $\delta_1 = \phi_1 + \gamma_1$ and $\delta_2 = \phi_2 + \gamma_2$. However, depending on the geometry, sign ambiguities may arise for $\gamma$ and $\phi$. Since the angle cannot take negative values, $\delta$ can be expressed in three possible forms: $\phi + \gamma$, $-\phi + \gamma$, or $\phi - \gamma$. When considered in pairs, $\delta_1$ and $\delta_2$ yield a total of nine possible combinations. This section outlines each case and discusses how these ambiguities can be resolved.

\subsection{Sign Ambiguity: \texorpdfstring{$\gamma$}{gamma}}

\begin{figure}[hbtp]
    \centering
    \includegraphics[width=3.25in]{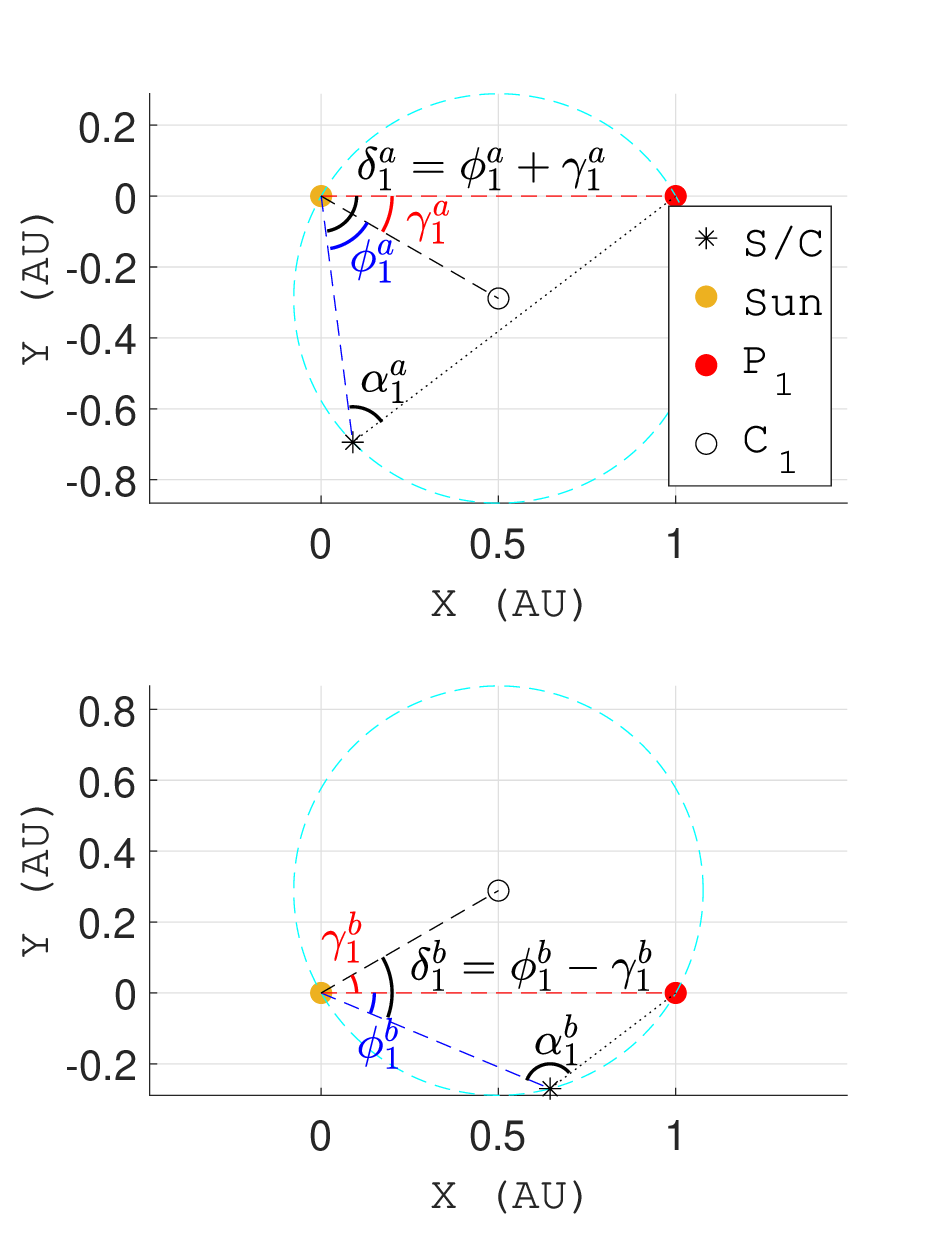}
    \caption{Sign ambiguity cases for $\gamma$. $\delta_1=\phi_1+\gamma_1$ (top) and $\delta_1=\phi_1-\gamma_1$ (bottom).}
    \label{Fig:gamma_ambiguous}
\end{figure}

First, the sign ambiguity cases for $\gamma$ are illustrated in Fig.~\ref{Fig:gamma_ambiguous}. The upper diagram (case a) corresponds to a positive sign for $\gamma$, whereas the lower diagram (case b) corresponds to a negative sign. Since the same geometry applies to planet 2, the figures focus on the Sun (orange), the spacecraft (blue), and planet 1 (red). The circumcircle is indicated by a cyan-dotted curve. In this configuration, the position of the planet is fixed on the X-axis at a distance of 1~AU from the Sun, while the spacecraft is located 0.7~AU from the Sun.

\begin{figure}[hbtp]
    \centering
    \includegraphics[width=1.0\textwidth]{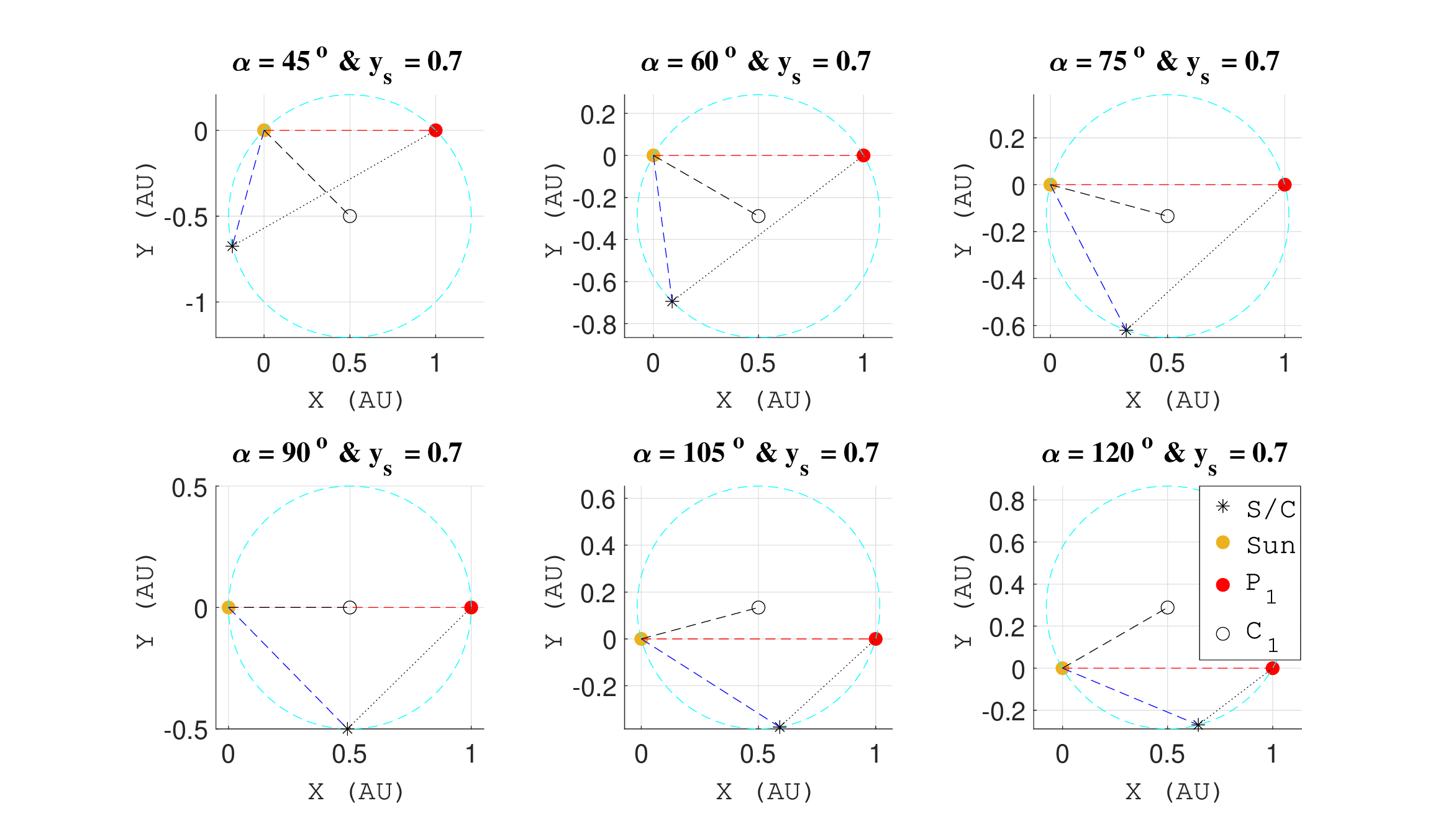}
    \caption{Geometries varying measurement $\alpha$}
    \label{Fig:gamma_solution}
\end{figure}

The sign ambiguity for $\gamma$ can be resolved in a straightforward manner. Fig.~\ref{Fig:gamma_solution} illustrates several geometries corresponding to different measurement values. In these cases, the angle $\alpha$ takes values of $45^\circ$, $60^\circ$, $75^\circ$, $90^\circ$, $105^\circ$, and $120^\circ$, while $y_s$ is fixed at 0.7~AU. The angle $\phi$ is defined as spacecraft-Sun-center (between the blue and black dotted lines), $\gamma$ as center-Sun-$P_1$ (between the black and red dotted lines), and $\delta$ as spacecraft-Sun-$P_1$ (between the blue and red dotted lines).

As $\alpha$ increases from $45^\circ$ to $75^\circ$, the angle $\gamma$ decreases, as illustrated in Fig.~\ref{Fig:gamma_solution}. In these cases, $\delta$ is equal to the sum of $\phi$ and $\gamma$. When $\alpha$ reaches $90^\circ$, the triangle becomes a right triangle and $\gamma$ reduces to zero. For larger values, such as $\alpha = 105^\circ$ and $\alpha = 120^\circ$, the configuration forms an obtuse triangle, and $\delta$ is expressed as $\phi - \gamma$. Consequently, the sign of $\gamma$ becomes negative. In summary, when the measurement angle $\alpha$ is less than $90^\circ$, $\gamma$ is positive; for $\alpha$ greater than $90^\circ$, $\gamma$ is negative.

\subsection{Sign Ambiguity: \texorpdfstring{$\phi$}{phi}}

\begin{figure}[hbtp]
    \centering
    \includegraphics[width=3.25in]{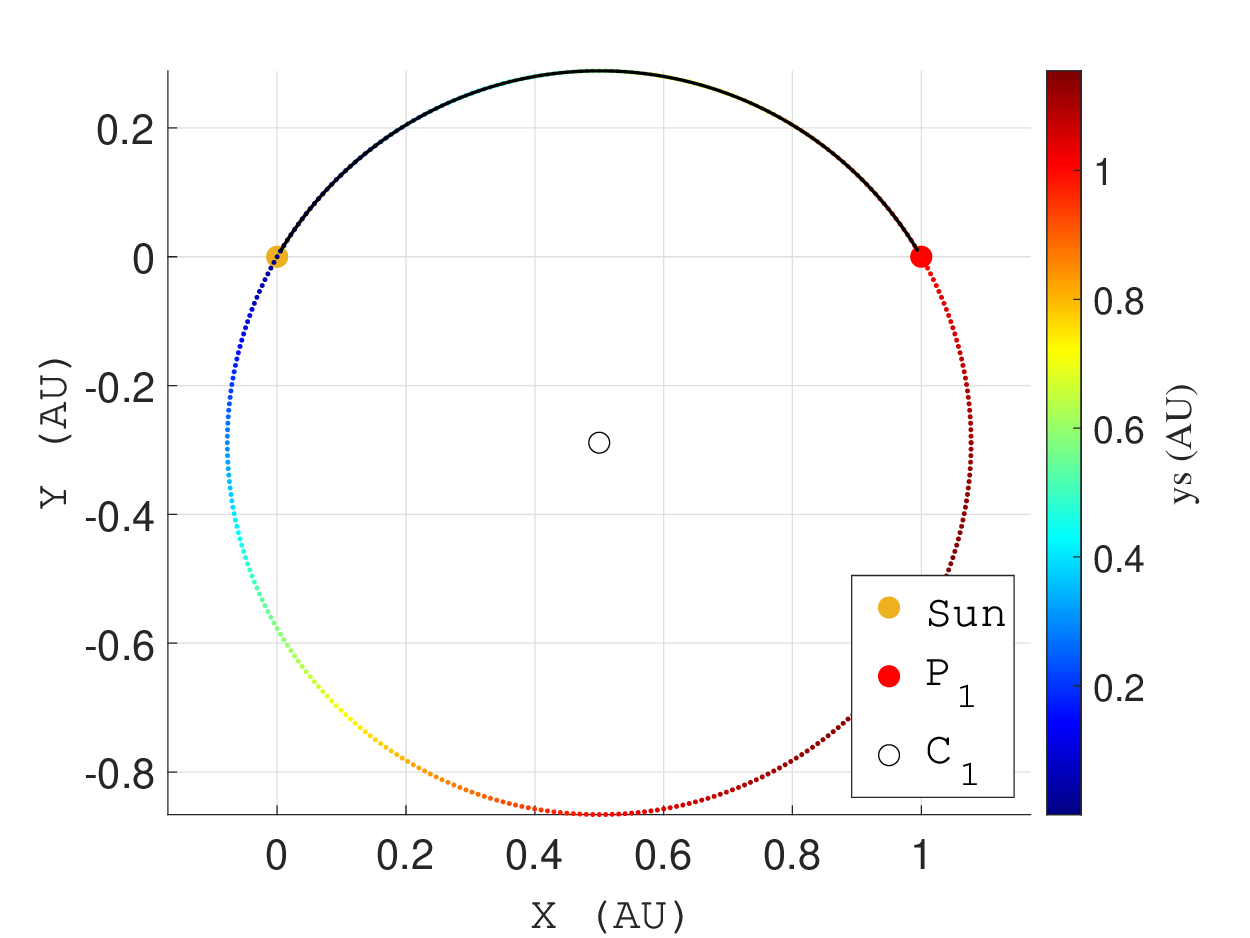}
    \caption{Possible locations of the spacecraft on the given geometry.}
    \label{Fig:circle}
\end{figure}

The sign ambiguity for $\phi$ is more challenging, as it cannot be resolved directly from the measurements. Fig.~\ref{Fig:circle} illustrates the possible locations of the spacecraft which are consistent with the given geometry. As in the analysis of the $\gamma$ sign ambiguity, the case is described here for $P_1$, although the same situation may arise for $P_2$ as well. The Sun is located at the origin, and the planet is positioned on the X-axis at a distance of 1~AU from the Sun. Points of different colors indicate possible spacecraft locations when the measurement angle is $60^\circ$, with the colors corresponding to different distances between the spacecraft and the Sun. The black curve represents the remaining locus of the circle.

By the inscribed angle theorem, the Sun-spacecraft-planet angle will be the same for all points on the circumcircle below the Sun-planet line. Above the Sun-planet line, the angle will be different, so the spacecraft cannot be above the Sun-planet line. These infeasible locations are the black points on the circumcircle. On the colored arc, the measurement angle remains constant, but the spacecraft-Sun distance varies along the circumference. In Fig.~\ref{Fig:circle}, the colorbar indicates the distance from the Sun to the spacecraft, $y_s$.

\begin{figure}[hbtp]
    \centering
    \includegraphics[width=3.25in]{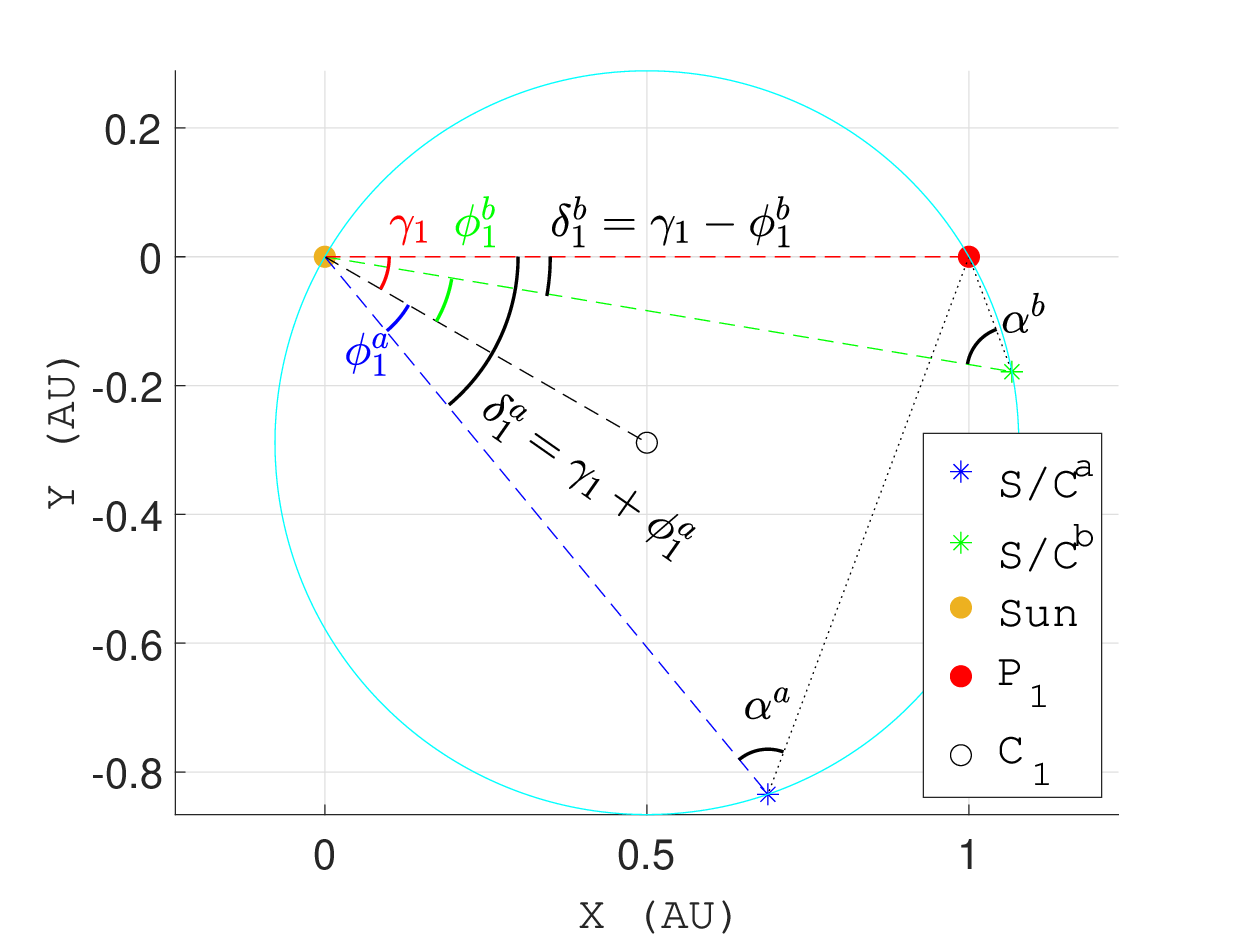}
    \caption{An example case for $\phi$ sign ambiguity.}
    \label{Fig:phi_ex}
\end{figure}

Fig.~\ref{Fig:phi_ex} illustrates an example of the $\phi$ sign ambiguity when $y_s = 1.0816$~AU. Two cases are shown, labeled with superscripts (a) and (b). In both cases, the measurement angles $\alpha^a$ and $\alpha^b$ are identical, as is the value of $y_s$. Because $\alpha$ remains unchanged, the radius of the circumcircle is the same according to Eq.~\eqref{eq:r1r2}, which in turn makes $\gamma_1$ identical from Eq.~\eqref{eq:gamma1}. Since $y_s$ is also fixed, $\phi^a_1$ and $\phi^b_1$ are equal as given by Eq.~\eqref{eq:phi}. Therefore, all intermediate quantities are the same for cases (a) and (b). The difference arises in the expression for $\delta_1$: in case (a), $\delta^a_1 = \gamma_1 + \phi^a_1$, whereas in case (b), $\delta^b_1 = \gamma_1 - \phi^b_1$.

\begin{figure}[hbtp]
    \centering
    \includegraphics[width=3.25in]{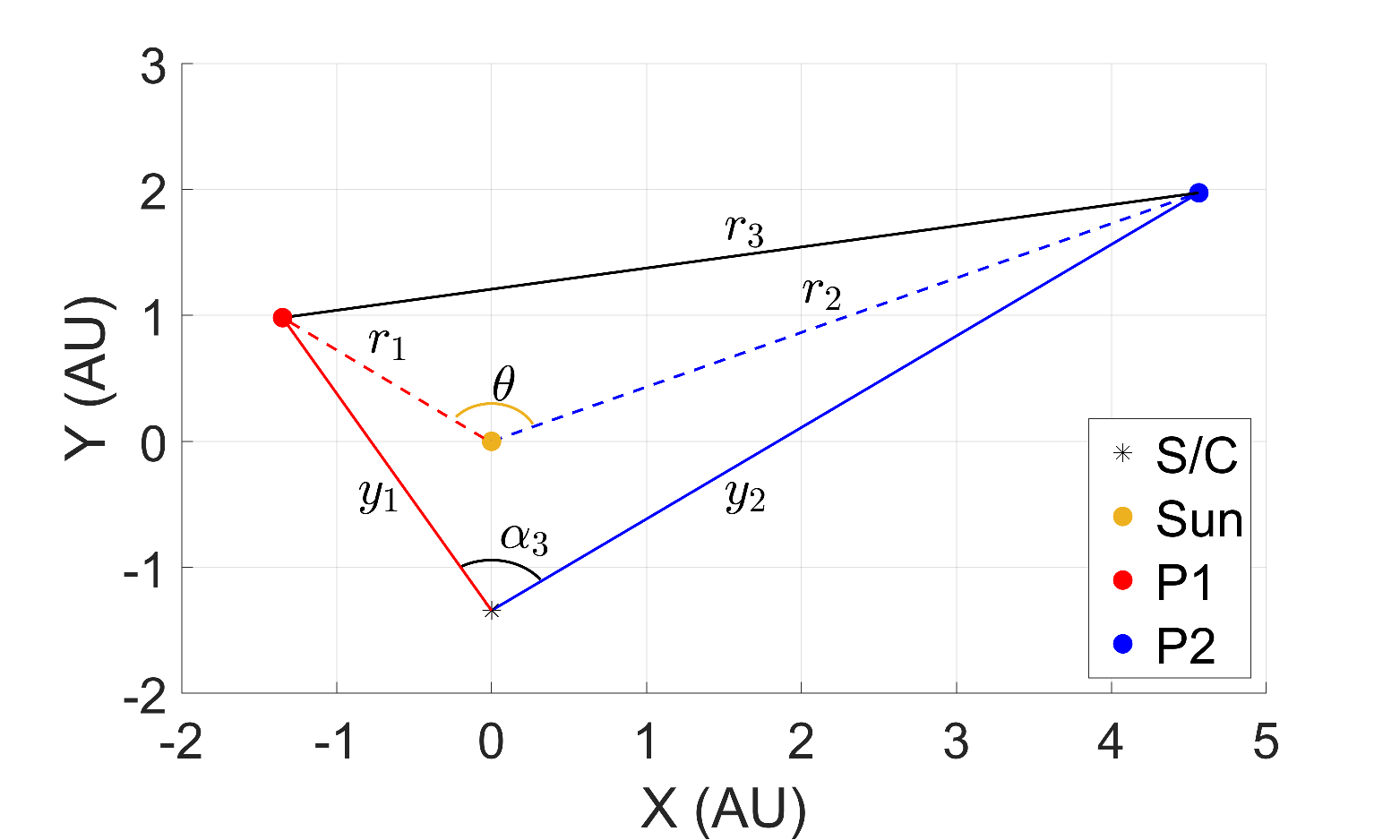}
    \caption{A geometry for the spacecraft, planet 1 and planet 2.}
    \label{Fig:y1y2}
\end{figure}

These ambiguities can arise whenever the angle $\gamma$ is positive, making it difficult to resolve the issue by considering a single system alone. Instead, both planets need to be taken into account. Fig.~\ref{Fig:y1y2} illustrates a geometry involving the spacecraft, planet~1, and planet~2, similar with Fig.~\ref{Fig:geometry}. In Fig.~\ref{Fig:y1y2}, $r_3$ denotes the distance from planet~1 to planet~2, which is obtained from ephemerides. Based on the measurements, the angle $\alpha_3$, defined between planet~1, the spacecraft, and planet~2, can be computed as follows:

\begin{equation} \label{eq:gamma3}
    \begin{aligned}
        \alpha_3 = \cos ^{-1}(\hat{\rho_1}\cdot \hat{\rho_2})
    \end{aligned}
\end{equation}

Consider the geometry shown in Fig.~\ref{Fig:geometry}, where both $\alpha_1$ and $\alpha_2$ are smaller than $90^\circ$. In this case, the possible signs of $\phi_1$ and $\phi_2$ may be either positive or negative, resulting in four possible combinations for $y_s$. For each candidate value, the law of sines can be applied to compute the distances from the spacecraft to planets~1 and~2, denoted $y_1$ and $y_2$, respectively, as follows:

\begin{equation} \label{eq:y1y2}
    \begin{aligned}
        y_1 = {2R_1}{\sin (\delta_1)}\\
        y_2 = {2R_2}{\sin (\delta_2)}
    \end{aligned}
\end{equation}

\noindent

Here, $y_1$ and $y_2$ each take two possible values depending on the signs of $\phi_1$ and $\phi_2$, resulting in a total of four combinations. A determinant equation, denoted $D$, can then be formulated using the law of cosines as follows:

\begin{equation} \label{eq:D}
    \begin{aligned}
        D = y_1^2+y_2^2-2y_1y_2\cos (\alpha_3)-r_3^2
    \end{aligned}
\end{equation}

Both sign choices for $\phi$ may appear valid when considered individually for the Sun-spacecraft-$P_1$ or Sun-spacecraft-$P_2$ configurations. However, Eq.~\eqref{eq:D} is satisfied only when the correct signs of $\phi$ are assigned. During the iterative root-finding process in Eq.~\eqref{eq:fys}, the appropriate sign combination is determined at each step by selecting the case that minimizes the absolute value of $D$ in Eq.~\eqref{eq:D} before updating the iterative variable. If the initial guess for $y_s$ is poor, convergence may not be achieved. Nevertheless, prior information about the spacecraft’s orbit provides an estimated value of $y_s$, which is sufficient for the proposed method. In the test cases, an initial guess with up to 10\% error in $y_s$ converged successfully.

\section{Ambiguity-Free Solution}

Taking into account the sign ambiguity cases discussed above, Eq.~\eqref{eq:sin_del} can be rewritten as follows:

\begin{equation} \label{eq:sind}
    \begin{aligned}
        \sin \delta_i &= \sin (s_{\phi_i}\phi_i + s_{\gamma_i}\gamma_i) = \frac{s_{\phi_i}r_i \sqrt{4R_i^2 -y_s^2} + s_{\gamma_i} y_s \sqrt{4R^2_i - r^2_i}}{4R^2_i} &\text{where } i = 1, 2
    \end{aligned}
\end{equation}

\noindent
where $s_{\phi_i}$ and $s_{\gamma_i}$ denote the signs of $\phi_i$ and $\gamma_i$, respectively. Similarly, the cosine term can be obtained from Eq.~\eqref{eq:cos_del} as follows:

\begin{equation} \label{eq:cosd}
    \begin{aligned}
        \cos \delta_i &= \cos (s_{\phi_i}\phi_i + s_{\gamma_i}\gamma_i) = \frac{y_s r_i - s_{\phi_i}s_{\gamma_i}\sqrt{4R^2_i-y_s^2} \sqrt{4R^2_i - r^2_i}}{4R^2_i}
    \end{aligned}
\end{equation}

\noindent
Accordingly, Eq.~\eqref{eq:PQC} becomes:

\begin{equation} \label{eq:PQ}
    \begin{aligned}
        P_i(y_s) &= y_s r_i - s_{\phi_i} s_{\gamma_i} \sqrt{4R^2_i-y_s^2} \sqrt{4R^2_i - r^2_i}\\
        Q_i(y_s) &= s_{\phi_i} r_i \sqrt{4R^2_i-y_s^2} + s_{\gamma_i} y_s \sqrt{4R^2_i - r^2_i}
    \end{aligned}
\end{equation}

To solve the root-finding problem in Eq.~\eqref{eq:fys} with Newton's method, the derivative of $f(y_s)$ with respect to $y_s$ is required. This derivative can be computed analytically as follows:

\begin{equation} \label{eq:df}
    \begin{aligned}
        \frac{df(y_s)}{dy_s} = P'_1(y_s) P_2(y_s) + P_1(y_s)P'_2(y_s) - \left(Q'_1(y_s) Q_2(y_s) + Q_1(y_s) Q'_2(y_s)\right ) \cdot \hat{n}_1 \hat{n}_2
    \end{aligned}
\end{equation}

\noindent
where the derivatives of $P_i(y_s)$ and $Q_i(y_s)$ are given by

\begin{equation} \label{eq:dPdQ}
    \begin{aligned}
        P_i'(y_s) &= \frac{dP_i(y_s)}{dy_s} = r_i + s_{\phi_i} s_{\gamma_i} \frac{y_s \sqrt{4R_i^2 - r_i^2}}{\sqrt{4R_i^2-y_s^2}}\\
        Q_i'(y_s) &= \frac{dQ_i(y_s)}{dy_s} = -s_{\phi_i}\frac{r_iy_s}{\sqrt{4R_i^2-y_s^2}} + s_{\gamma_i}\sqrt{4R_i^2-r_i^2}
    \end{aligned}
\end{equation}

\noindent
With this, the distance from the spacecraft to the Sun, $y_s$ can be computed from Newton's method. It is noted that if $\gamma_i$ is determined to be negative from the measurements $\alpha_i$, then $\phi_i$ must be positive. In this case, evaluation of the determinant in Eq.~\eqref{eq:D} is not necessary. The entire process is summarized in Algorithm~\ref{alg:ys}.

\begin{minipage}{.8\linewidth}
\begin{algorithm}[H]
    \caption{Ambiguity-Free Solution}\label{alg:ys}
    \begin{algorithmic}
        \Require $\hat{\rho}_0, \hat{\rho}_1, \hat{\rho}_2, \vec{r}_1, \vec{r}_2, y_0$

        \State Initialize: $y_S \leftarrow y_0$
        \State $\alpha_i = \cos^{-1}(\hat{\rho}_0 \hat{\rho}_i) \qquad \text{for } i = 1, 2$

        \State $\hat{n}_i = \frac{\hat{\rho}_0 \times \hat{\rho}_i}{||\hat{\rho}_0 \times \hat{\rho}_i||}$

        \State $R_i = \frac{r_i}{2 \sin (\alpha_i)}$

        \State $x_{c, i} = \sqrt{R_i^2 - \frac{y_s^2}{4}}$

        \State $\sin \phi_i = x_{c, i} / R_i$
        \State $\cos \phi_i = y_s / (2R_i)$

        \State $\cos \gamma_i = r_i/(2R_i)$
        \State $\sin \gamma_i = \sqrt{4R_i^2-r_i^2}/(2R_i)$

        \If{$\alpha_i > 90^{\circ}$}
            \State $ s_{\gamma_i} = -1$
            \State $ s_{\phi_i} = +1$
        \Else
            \State $ s_{\gamma_i} = +1$
        \EndIf

        \While {$y_s$ not converged}
            \If {$s_{\gamma_1} < 0$ and $s_{\gamma_2} < 0$}
                \State Compute $f(y_s)$ from Eq. \eqref{eq:fys}, \eqref{eq:PQC}, and \eqref{eq:PQ}.

                \State Compute $f'(y_s)$ from Eq. \eqref{eq:df} and \eqref{eq:dPdQ}.
    
                \State $y_s = y_s - f(y_s) / f'(y_s)$

            \Else

                \State $\delta_i = s_{\phi_i}\phi_i + s_{\gamma_i} \gamma_i$
                \State $y_i = 2R_i\sin\delta_i$
    
                \State $\cos(\alpha_3) = \hat{\rho}_1\hat{\rho}_2$
    
                \State $r_3 = ||\vec{r}_2 - \vec{r}_1||$
    
                \State $D = ||y_1^2+y_2^2-2y_1y_2\cos (\alpha_3) - r_3^2||$
    
                \State Choose $s_{\phi_i}$ and $s_{\gamma_i}$ combination whose D is smallest.
    
                \State Compute $f(y_s)$ from Eq. \eqref{eq:fys}, \eqref{eq:PQC}, and \eqref{eq:PQ}.
    
                \State Compute $f'(y_s)$ from Eq. \eqref{eq:df} and \eqref{eq:dPdQ}.
    
                \State $y_s = y_s - f(y_s) / f'(y_s)$
            \EndIf
        \EndWhile
        
        \State \textbf{Outputs:} $y_s$
    \end{algorithmic}
\end{algorithm}
\end{minipage}

\section{Inertial Position}
Once the distance between the Sun and the spacecraft is determined, the inertial position of the spacecraft can be computed. Returning to the original geometry in Fig.~\ref{Fig:phi_ex}, and by applying the law of cosines, the distance \(y_1\) between the spacecraft and \(P_1\), as well as the distance \(y_2\) between the spacecraft and \(P_2\), can be determined:

\begin{equation} \label{eq:y1y2_square}
    \begin{aligned}
        y^2_1 = y^2_s + r^2_1 - 2y_sr_1 \cos \delta_1 \\
        y^2_2 = y^2_s + r^2_2 - 2y_sr_2 \cos \delta_2
    \end{aligned}
\end{equation}

Next, the process of trilateration is employed to determine the position of the spacecraft in inertial space. The procedure is adapted from Ref.~\cite{fang1986trilateration}. The base frame $\textbf{\textit{B}} = \{\hat{i}, \hat{j}, \hat{k}\}$ is defined with respect to the inertial frame as follows:

\begin{equation} \label{eq:ijk}
    \begin{aligned}
        \hat{i} &= \hat{r}_1 \\
        \hat{j} &= \frac{\vec{r}_2 - (\vec{r}_2 \cdot \hat{i})\hat{i}}{||\vec{r}_2 - (\vec{r}_2 \cdot \hat{i})\hat{i}||}\\
        \hat{k} &= \hat{i} \times \hat{j}
    \end{aligned}
\end{equation}

\noindent
The base frame is not to be confused with the spacecraft's body frame. With this base frame, the components of the spacecraft's position vector in the base frame can be computed:

\begin{equation} \label{eq:r_base}
    \begin{aligned}
        r^B_x &= \frac{y_s^2-y^2_2+r^2_2}{2r_2} \\
        r^B_y &= \frac{y_s^2-y^2_1+r^2_1 - 2(\vec{r}_1 \cdot \hat{i})r^B_x}{2(\vec{r}_1 \cdot \hat{j})} \\
        r^B_z &= \pm \sqrt{y^2_s - (r^B_x)^2 - (r^B_y)^2}
    \end{aligned}
\end{equation}

\noindent
Here, the sign ambiguity in the $z$-component of the position arises from the fact that three spheres intersect symmetrically above and below the plane containing the Sun, $P_1$, and $P_2$. This ambiguity cannot be resolved without additional measurements; the correct value must be determined from context~\cite{fang1986trilateration}. 
If an additional object $P_3$ is visible, the same approach can be applied using a different triple (e.g., $P_0, P_1, P_3$), producing additional position candidates. Comparing the solutions across triplets provides a direct consistency check: among the symmetric $\pm r^B_z$ candidates in Eq. \ref{eq:r_base}, the mutually consistent pair identifies the correct spacecraft position and resolves the remaining sign ambiguity.

The transformation matrix that converts vectors from the base frame to the inertial frame is given by  $T^I_B = [\hat{i}, \hat{j}, \hat{k}].$ Using this transformation matrix, the position vector in the inertial frame can be expressed as:

\begin{equation} \label{eq:r_i}
    \begin{aligned}
        \textbf{r}^I_{sc/S} = T^I_B \begin{bmatrix} r^B_x \\ r^B_y \\ r^B_z \end{bmatrix}
    \end{aligned}
\end{equation}

\noindent
Once the inertial position vector has been computed, it can be used to obtain mathematical representations of the three measurement vectors in the inertial frame, after which any attitude determination algorithm may be applied to compute the spacecraft's attitude. 

\section{Observability Analysis}

\begin{figure}[hbtp]
    \centering
    \includegraphics[width=3.25in]{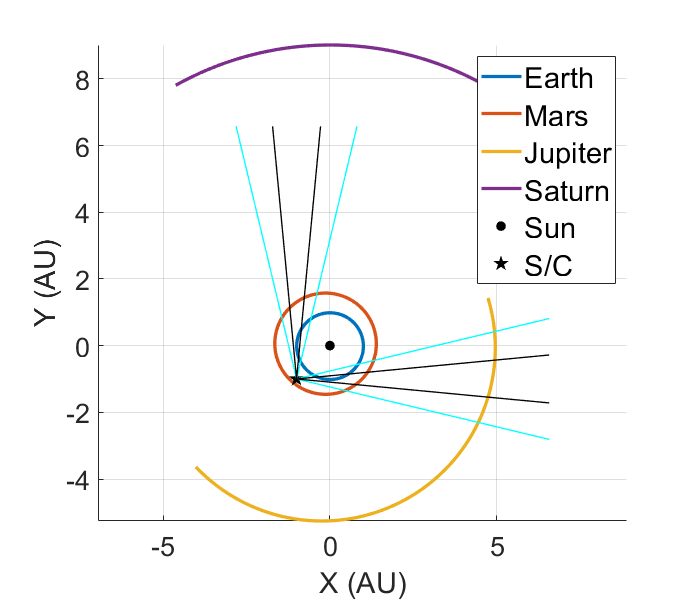}
    \caption{An example geometry of the spacecraft with different fields of view (black: 10.84 and cyan: 26.9) and planets' orbits in heliocentric frame.}
    \label{Fig:Ob_geo}
\end{figure}

In this section, a brief observability analysis is presented using two camera fields of view (FoVs): $10.84^\circ$, corresponding to the MQ013MG-E2 camera with the Fujinon HF35HA lens, and $26.9^\circ$, representing a low-resolution case in \cite{broschart2019kinematic}. A representative fixed geometry is adopted, as illustrated in Fig.~\ref{Fig:Ob_geo}, in which the spacecraft is located at $[-1,\;-1,\;0]$ and equipped with two cameras: one boresighted along the positive $x$-axis and the other along the positive $y$-axis. This configuration is used to assess observability under nominal camera pointing and Sun-exclusion constraints. The cyan rays indicate the larger FoV ($26.9^\circ$), while the black rays indicate the smaller FoV ($10.84^\circ$). In this geometry, the minimum Sun--boresight separation angle is $45^\circ$ for the $+x$-boresighted camera, so the Sun remains outside both camera FoVs and direct solar illumination is avoided, as shown in Fig.~\ref{Fig:Ob_geo}. Observability is evaluated over a five-year interval from 1 January 2030 to 1 January 2035.

\begin{figure}[hbtp]
    \centering
    \includegraphics[width=3.2in]{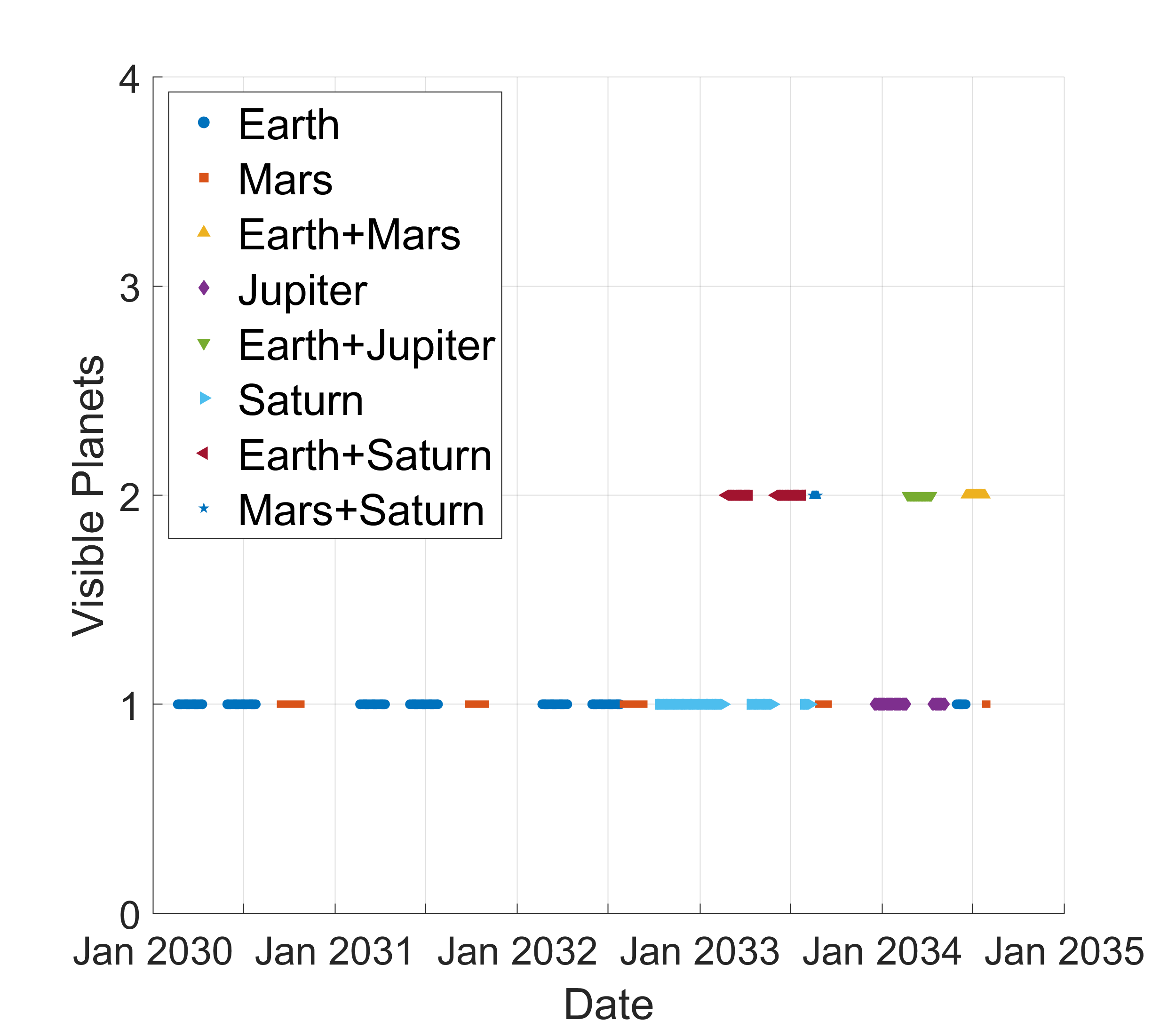}
    \vfill
    \includegraphics[width=3.2in]{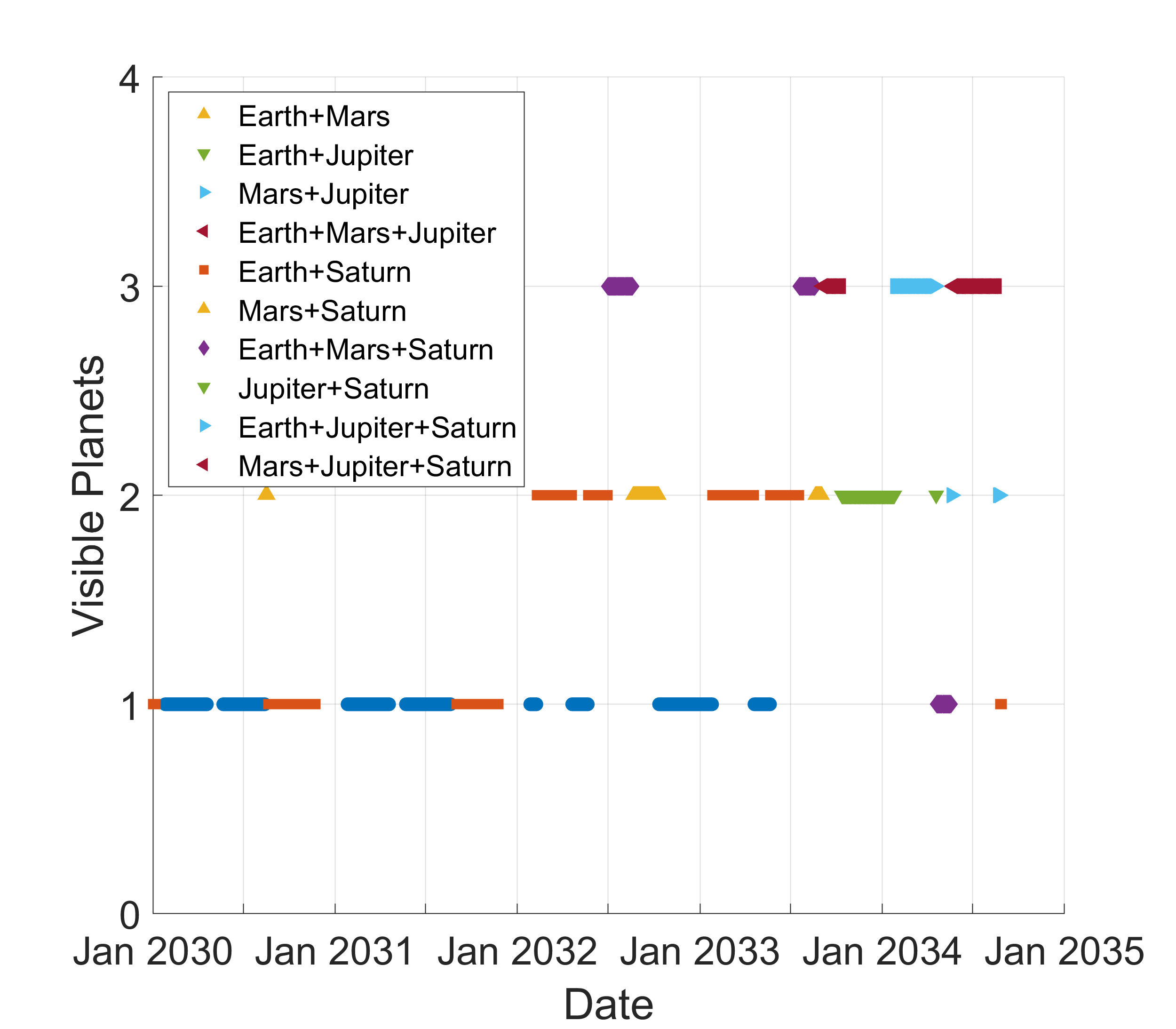}
    \caption{Visible planet combinations with different field of view: 10.84 (top) and 26.9 (bottom)}
    \label{Fig:ob_pl}
\end{figure}

Because the Sun-line direction can be provided by a Sun sensor, the proposed method is applicable whenever two celestial bodies are simultaneously observed within the fields of view of the two cameras. Therefore, simultaneous inclusion of three objects within a single camera FoV is not required; the method only requires two observed celestial-body lines of sight together with the Sun-line direction. The number of observable planets and the corresponding planet combinations over the analysis interval are summarized in Fig.~\ref{Fig:ob_pl}. The top and bottom plots correspond to the $10.84^\circ$ and $26.9^\circ$ FoV cases, respectively. Over the five-year period, the smaller FoV yields two-planet visibility for 211 days (11.55\%). In contrast, the larger FoV yields two-planet visibility for 734 days (40.16\%) and three-planet visibility for 294 days (16.09\%). Note that the two-planet count includes the three-planet cases and therefore represents the number of days with two or more visible planets for the $26.9^\circ$ FoV case.

Based on this analysis, the proposed method can be applicable; observability depends on the epoch, the spacecraft position and attitude, and the imposed Sun-exclusion angle. Feasibility can be improved by including Venus and Mercury among the candidate planets. Over the five-year interval, at least one planet is visible for 986 days, corresponding to 53.97\%, in the $10.84^\circ$ FoV case, and for 1480 days, corresponding to 81.01\%, in the $26.9^\circ$ FoV case. To further mitigate the limited availability of multi-planet observations, additional celestial bodies, such as selected asteroids, may also be considered as targets, thereby increasing the applicability of the proposed method. The observability results presented here are based on bright planetary targets; extension to fainter objects is subject to camera sensitivity and stray-light performance and may require larger Sun separation angles or longer exposure times.

\section{Numerical Examples}
In this section, three numerical examples are presented to account for the three possible combinations of the $\delta$ angle: $\delta = \phi + \gamma$, $\delta = \phi - \gamma$, and $\delta = -\phi + \gamma$. For each case, the detailed problem parameters and the corresponding solutions are provided.

In these examples, the unknown inertial position of the spacecraft is fixed as $\textbf{r}_{sc/S} = [0.3356, -1.3423, 0.00939]^T \, \text{AU},$ relative to the Sun. The corresponding distance from the Sun to the spacecraft is $y_s=1.3836$ AU. For the root-finding process, the initial guess is chosen as $y_{0} = 1.1\,y_s = 1.522$ AU. One of the measurements is fixed, with the Sun taken as the origin of the inertial frame. Furthermore, the spacecraft attitude with respect to the inertial frame is specified using a 3-1-3 Euler angle sequence, where $\theta_1 = 30^\circ$, $\theta_2 = -45^\circ$, and $\theta_3 = 120^\circ$. The corresponding direction cosine matrix of the spacecraft is then given by:

\[
    \text{DCM}^B_I =
    \begin{bmatrix}
    -0.7392  &  0.57322 & -0.35355 \\
    -0.28033 & -0.7392  & -0.61237 \\
    -0.61237 & -0.35355 &  0.70711
    \end{bmatrix}
\]

To compute the FOV per pixel, the camera and lens models selected are the MQ013MG-E2 and Fujinon HF35HA, respectively. The hardware's horizontal and vertical FOVs are $10.84^\circ$ and $8.68^\circ$, with a resolution of 1280 by 1024 pixels. Consequently, the uncertainties in right ascension and declination are calculated
$\Delta \alpha = \frac{10.84}{1280\times2} = 0.0042344^\circ/\mathrm{pix}$, $\Delta \delta = \frac{8.68}{1024 \times 2} = 0.0042383^\circ/\mathrm{pix}$. These uncertainties are applied to the measurements for $P_1$ and $P_2$. However, it is assumed that the measurement for the Sun, $P_0$, has no associated uncertainty. 
To account for uncertainty in the Sun (or $P_0$) line-of-sight measurement, the same angular noise model can be applied to $\Delta \alpha$ and $\Delta \delta$ (equivalently, by perturbing $\hat{\rho}_0$).
A Monte Carlo simulation is then performed 30,000 times to account for the effect of these uncertainties.

\subsection{Case 1: \texorpdfstring{$\delta = \phi + \gamma$}{delta = phi + gamma}}
At a given time, two position vectors of $P_1$ and $P_2$ relative to the Sun is given from the ephemerides: $\textbf{r}_1=[-1.3484, 0.9816, 0.0536]^T$ AU and $\textbf{r}_2=[4.5648, 1.9726, -0.1103]^T$ AU. In this case, $P_1$ and $ P_2$ are Mars and Jupiter. The corresponding geometry is illustrated in Fig.~\ref{Fig:case1}. In this geometry, despite an unknown attitude, the spacecraft takes the following unit vector measurements of the Sun and Planets:

\begin{figure}[hbtp]
    \centering
    \includegraphics[width=3.25in]{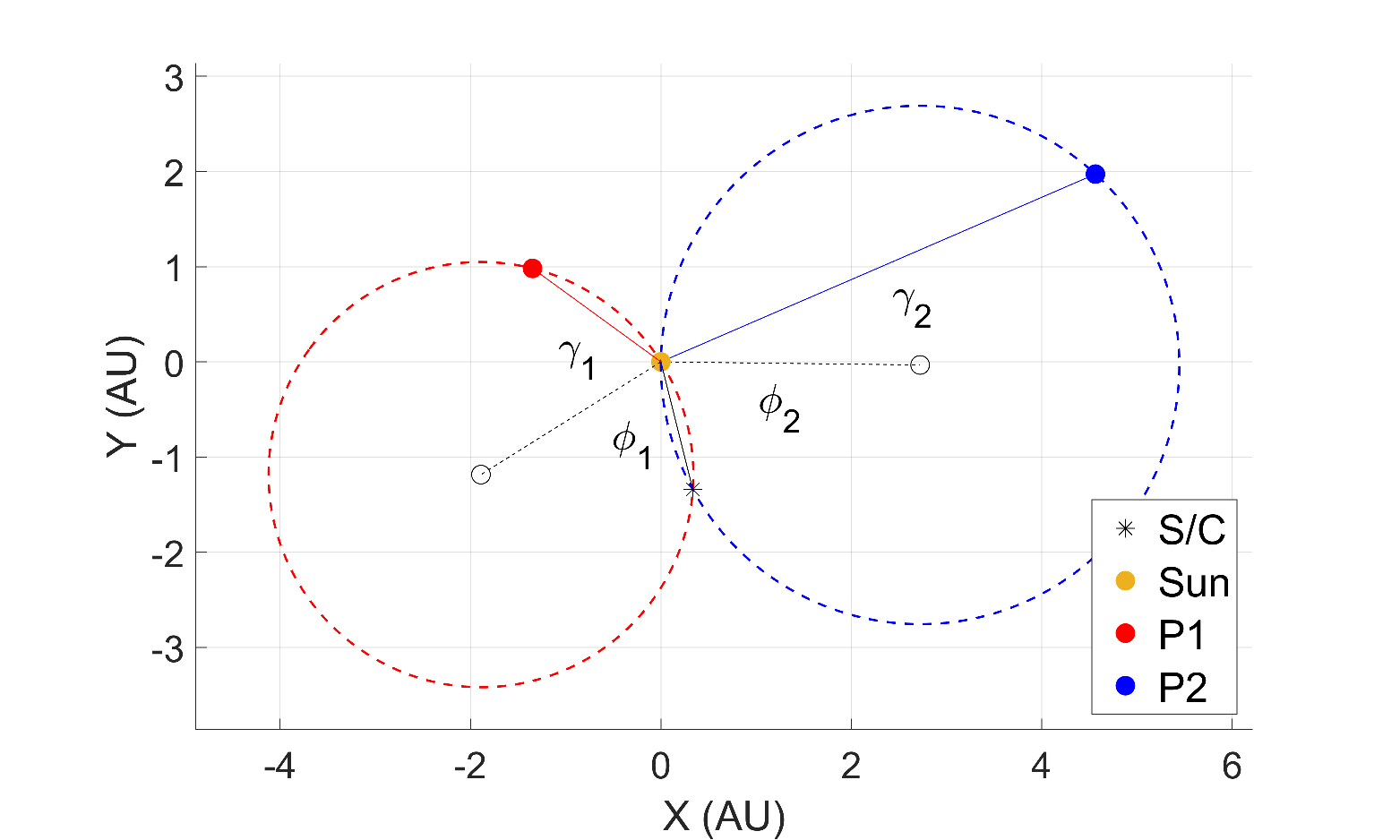}
    \caption{Geometry projected onto the XY plane for case 1: $\delta_1=\phi_1+\gamma_1$}
    \label{Fig:case1}
\end{figure}

\[
\hat{\boldsymbol{\rho}}_0 =
\begin{bmatrix}
0.738\\ -0.645\\ -0.199
\end{bmatrix},
\quad
\hat{\boldsymbol{\rho}}_1 =
\begin{bmatrix}
0.892\\ -0.443\\ 0.0839
\end{bmatrix},
\quad
\hat{\boldsymbol{\rho}}_2 =
\begin{bmatrix}
-0.220\\ -0.663\\ -0.716
\end{bmatrix}
\]

From the unit vector measurements, $\cos \alpha_1 = 0.928$ and $\cos \alpha_2 = 0.408$ are obtained from Eq.~\eqref{eq:alpha}. Substituting these values into Eq.~\eqref{eq:r1r2} yields radii for the circumcircles of $R_1 = 2.23 \,\text{AU}$ and $R_2 = 2.72 \,\text{AU}$. The corresponding $\gamma$ angles from Eq.~\eqref{eq:gamma1} and Eq.~\eqref{eq:gamma2} are then $\gamma_1 = 68.1^\circ$ and $\gamma_2 = 24.1^\circ$, respectively. Additionally, the signs of the $\gamma$ angles, $s_{\gamma i}$, are determined to be positive in both cases, as the cosine of $\alpha_i$ is positive in each instance. The dot product of $\hat{n}_1$ and $\hat{n}_2$ from the measurement in Eq.~\eqref{eq:nvec} is 0.99932. The angle between these two vectors, which is also the angle between the corresponding planes from Eq.~\eqref{eq:B}, is $2.11^\circ$. Thus, the geometry is nearly co-planar.

After completing the iterations for the root-finding process to determine $y_s$, the values of $x_{c,i}$ can be computed from Eq.~\eqref{eq:xc12}, and the corresponding $\phi$ angles can be obtained from Eq.~\eqref{eq:phi}, yielding $\phi_1 = 72.0^\circ$ and $\phi_2 = 75.3^\circ$. Since $s_{\gamma i}$ are both positive, $s_{\phi i}$ can be either positive or negative, leading to a total of four possible combinations. These are:

\[
\begin{bmatrix}
s_{\phi 1}, s_{\gamma 1}, s_{\phi 2}, s_{\gamma 2}
\end{bmatrix}
 = 
\begin{bmatrix}
    -1, +1, -1,+1 \\
    +1, +1, -1,+1 \\
    -1, +1, +1,+1 \\ 
    +1, +1, +1, +1
\end{bmatrix},
\quad
\begin{bmatrix}
\delta_1, \delta_2
\end{bmatrix}
 = 
\begin{bmatrix}
        -3.89^\circ,\quad-51.23^\circ\\
       140.03^\circ,\quad-51.23^\circ\\
        -3.89^\circ,\quad99.34^\circ\\
       140.03^\circ,\quad99.34^\circ
\end{bmatrix},
\quad
D(s_{\phi 1}, s_{\gamma 1}, s_{\phi 2}, s_{\gamma 2})
 = 
\begin{bmatrix}
      -17.943\\
      -8.7901\\
      -6.8722\\
      0
\end{bmatrix}
\]

\noindent
where all vectors are column vectors. Although $\delta_i$ should not be negative as an angle, determining its sign before completing the root-finding process is challenging. Furthermore, while $s_{\phi i}$ may be negative, this does not guarantee that $\delta_i$ will be negative. Therefore, Eq.~\eqref{eq:D} is employed to determine the sign of each angle. In this example, the sign combination with all positive values yields zero for the determinant, indicating the correct sign combination.

\begin{figure}[hbtp]
    \centering
    \includegraphics[width=0.9\textwidth]{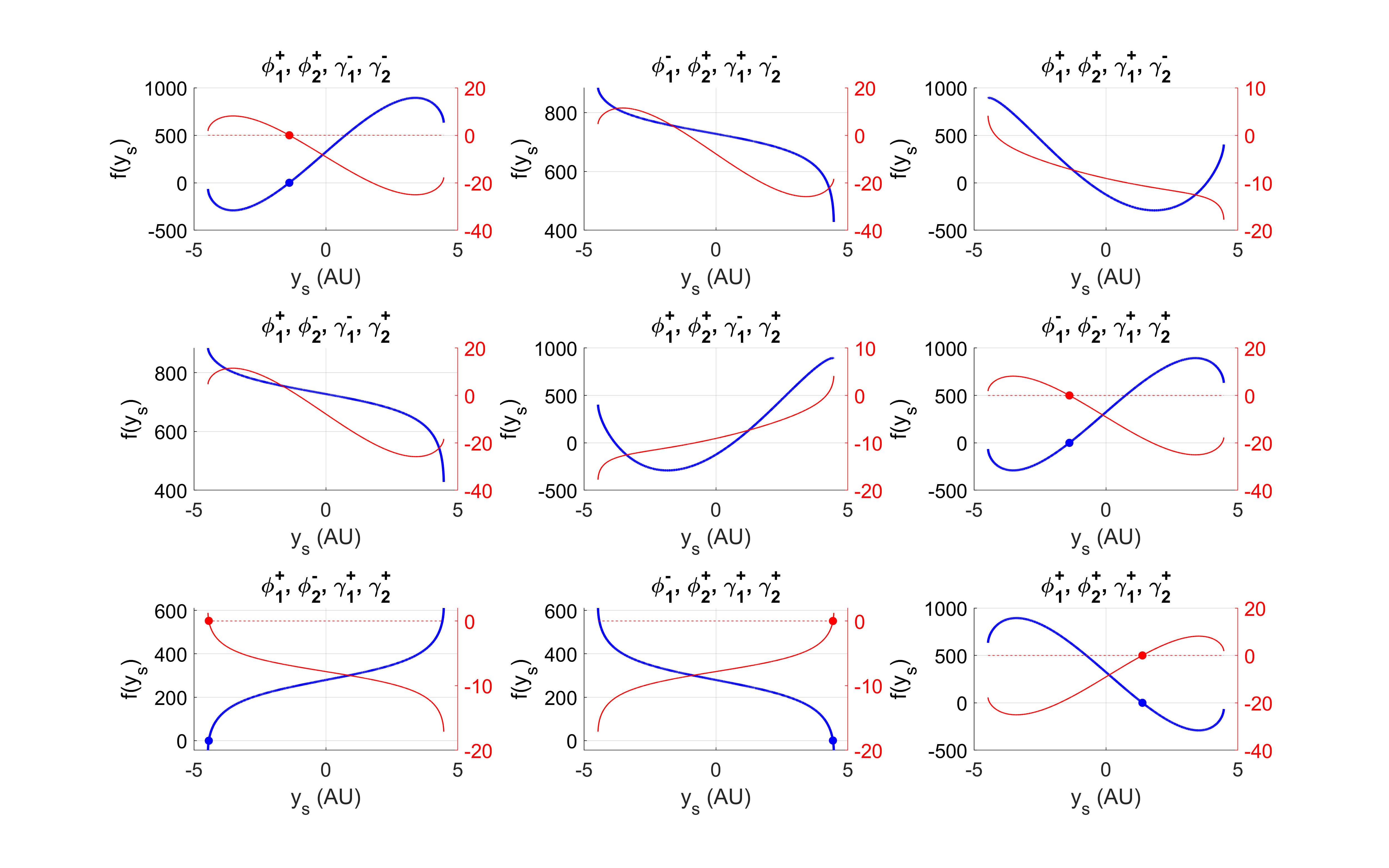}
    \caption{$y_s$ profiles for different sign combinations in Case 1, where superscripts in the titles denote the sign of each angle.}
    \label{Fig:case1_ys}
\end{figure}

Fig.~\ref{Fig:case1_ys} illustrates the $y_s$ profile for different sign combinations in Case 1, where superscripts in the titles denote the sign of each angle. The x-axis represents the solution space of $y_s$, while the left y-axis denotes the curve from Eq.~\eqref{eq:fys} (blue curve), and the right y-axis represents the determinant from Eq.~\eqref{eq:D} (red curve). Although $y_s$ is a distance and should be positive, the domain is selected from -6 AU to 6 AU for better visualization. For $y_s$ to be a valid solution, both $f(y_s)$ and $D$ must be zero. When both curves intersect at zero, the points are marked as circles. In Case 1, five solutions are found: two near -1.5 AU, one near -4.5 AU, and two positive solutions at $y_s = 1.3836$ AU and $y_s = 4.4354$ AU. Considering the geometry, the true solution is $y_s = 1.3836$ AU.

\begin{figure}[hbtp]
    \centering
    \includegraphics[width=3.25in]{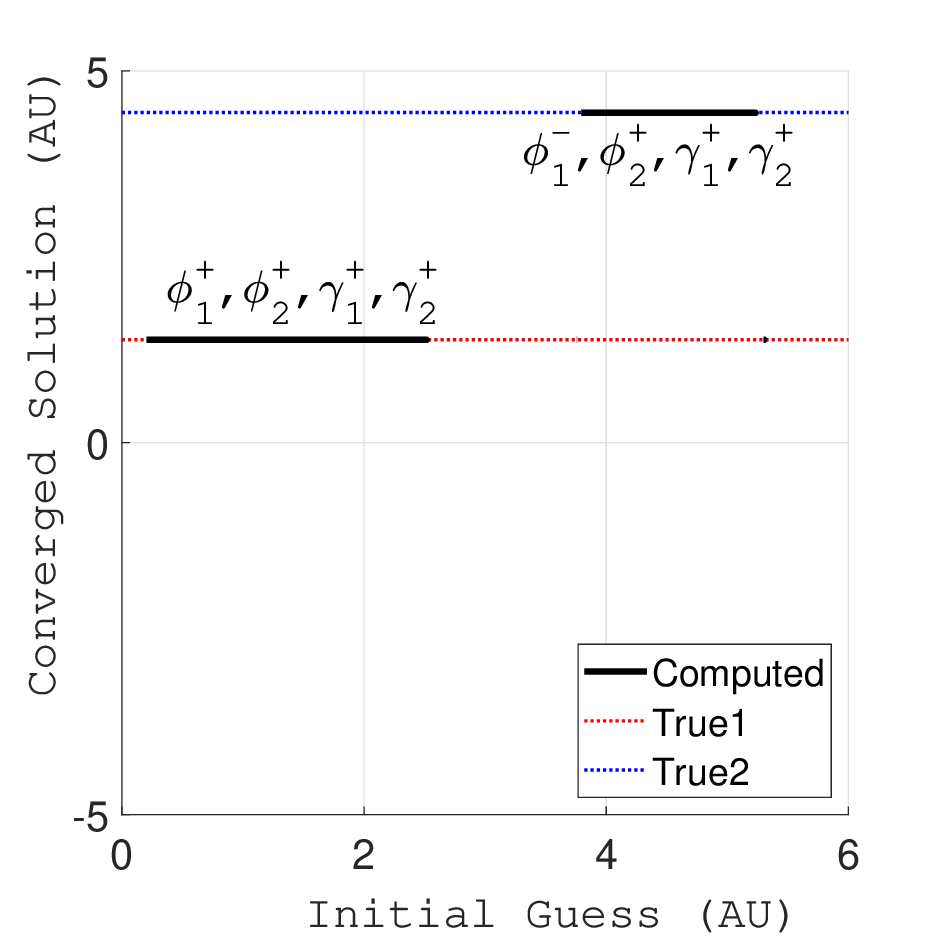}
    \caption{Converged solution $y_s$ versus initial guess $y_0$ in Case 1.}
    \label{Fig:case1_y0}
\end{figure}

To examine the solution space of $y_s$ as a function of the initial guess $y_0$, an additional simulation is performed for this case. The initial guess $y_0$ is varied from $0$ to $6$ AU using 3000 points, and the converged values of $y_s$ are computed. Fig. \ref{Fig:case1_y0} summarizes the resulting convergence behavior as $y_0$ varies. Because two positive solutions exist, the red and blue dotted lines indicate $y_s = 1.3836$ AU and $y_s = 4.4354$ AU, respectively. The black solid line shows the converged solution, with labels indicating the corresponding sign. For initial guesses in the range $0.20 \le y_0 \le 2.52$, the method converges to $y_s = 1.3836$ AU, whereas for $3.80 \le y_0 \le 5.24$, it converges to $y_s = 4.4354$ AU. For other initial guesses, the method selects other sign combinations for which no real solution exists. Because the spacecraft range is bounded in a given mission scenario, a coarse initial guess can be chosen from the feasible region, or multiple initial guesses can be tested to identify the physically consistent solution. Note that the size and location of the convergence basins depend on the observation geometry.

Since $y_s$ has been determined, the corresponding inertial position and attitude of the spacecraft can be computed. First, the base frame needs to be defined from Eq.~\eqref{eq:ijk}.
\[
\hat{i} = 
\begin{bmatrix}
    -0.808\\ 0.588\\ 0.0321
\end{bmatrix},
\qquad
\hat{j} = 
\begin{bmatrix}
    0.588\\ 0.809\\ -0.00677
\end{bmatrix},
\qquad
\hat{k} = 
\begin{bmatrix}
    -0.0300 \\0.0134 \\ -0.999
\end{bmatrix}
\]

\noindent
The components of the spacecraft position vector in this frame are computed through Eq.~\eqref{eq:r_base} to arrive at the position vector in the base frame.
$
\textbf{r}^{B+}_{SC/S} = [-1.06, -0.888, 0.0375]^T, 
\textbf{r}^{B-}_{SC/S} = [-1.06, -0.888, -0.0375]^T
$
where the sign of the superscript denotes the sign of the $z$-component in the base frame, as obtained from Eq.~\eqref{eq:r_base}. Although $y_s$ is unique and free from sign ambiguity, the Z-component in the base frame can take either a positive or negative value. These correspondence to two possible configurations, one above and one below the plane containing the Sun, $P_1$, and $P_2$. 

Finally, using Eq.~\eqref{eq:r_i}, the inertial position of the spacecraft is computed.
\[
\textbf{r}^{I+}_{SC/S} = 
\begin{bmatrix}
    0.33336 \\ -1.3413 \\ -0.065496
\end{bmatrix} \text{AU},
\qquad
\textbf{r}^{I-}_{SC/S} = 
\begin{bmatrix}
    0.3356 \\ -1.3423 \\ 0.00939
\end{bmatrix} \text{AU}
\]

\noindent
Since the two planes, spacecraft-Sun-$P_1$ and spacecraft-Sun-$P_2$, are nearly co-planar with a difference in only $2.11^\circ$, the two positions are similar to each other. In addition to the inertial position, the corresponding attitude, represented by the direction cosine matrices, can be computed using the TRIAD method. 
\[
DCM^{B+}_{I} = 
\begin{bmatrix}
    -0.74039, \quad 0.58368, \quad -0.33336 \\
    -0.28391, \quad -0.72109, \quad -0.632 \\
    -0.60927, \quad -0.37328, \quad 0.6996
\end{bmatrix},
\qquad
DCM^{B-}_{I} = 
\begin{bmatrix}
     -0.7392 , \quad 0.57322 , \quad -0.35355 \\
     -0.28033, \quad -0.7392 , \quad -0.61237 \\
     -0.61237, \quad -0.35355, \quad 0.70711
\end{bmatrix}
\]

\noindent
The choice of solution can be made based on prior knowledge from orbit determination. In this case, the correct solution is $\mathbf{r}^{I-}_{SC/S}$ and $DCM^{B-}_{I}$, which corresponds to the initial position presented, along with the 3-1-3 rotation sequence and Euler angles $\theta_1 = 30^\circ$, $\theta_2 = -45^\circ$.

\begin{figure}[hbtp]
    \centering
    \includegraphics[width=3.25in]{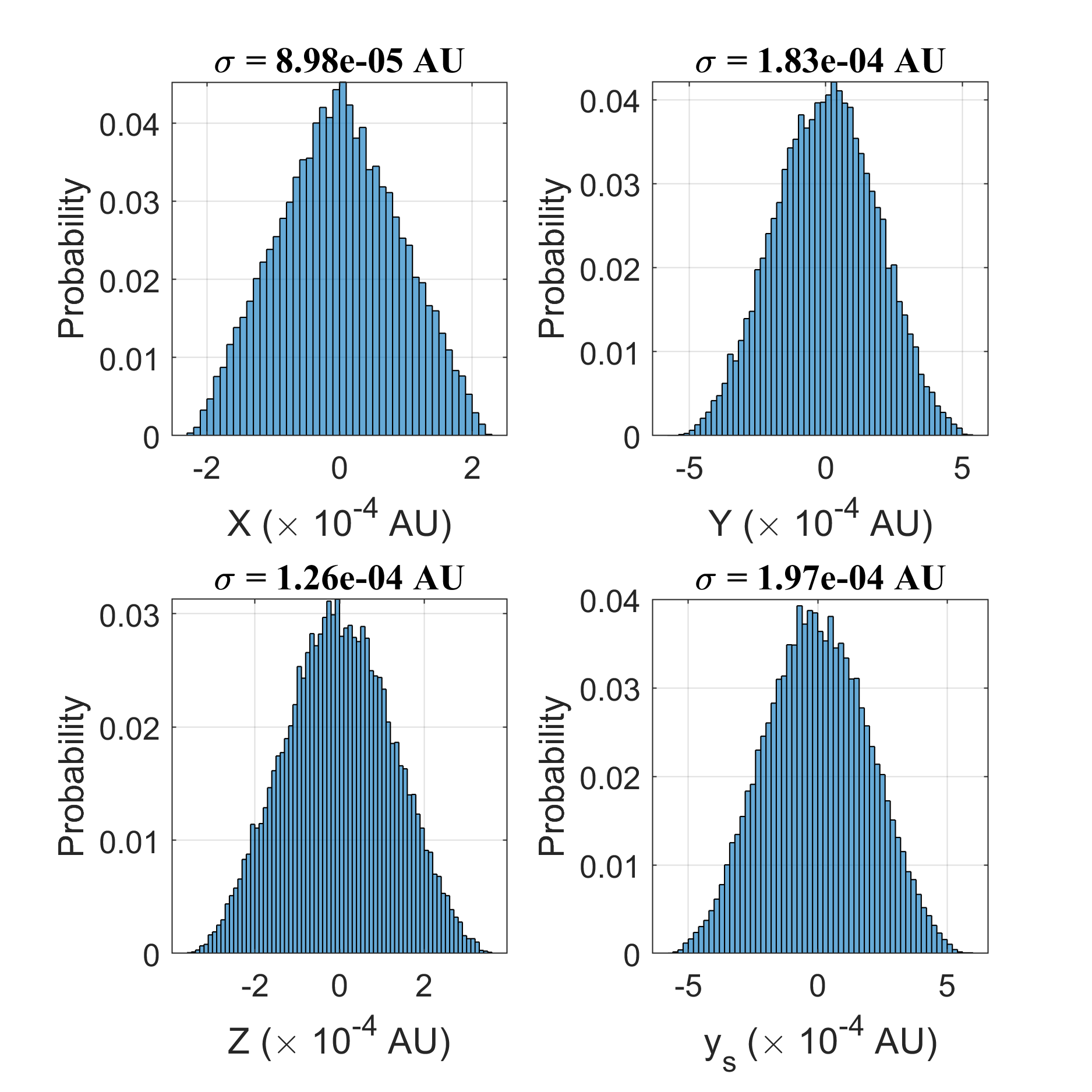}
    \caption{Probability histogram of the accuracies for each component of the spacecraft's inertial position and the distance in Case 1}
    \label{Fig:case1_pos}
\end{figure}

Considering the selected camera and lens, along with the FOVs per pixel, measurement uncertainties are now incorporated for $P_1$ and $P_2$. The histogram of the accuracies for each component of the spacecraft's inertial position and distance in Case 1 is shown in Fig.~\ref{Fig:case1_pos}. The largest standard deviation occurs in the y-direction, as the y-component of the position vector is the largest. Overall, the standard deviation of the distance is less than 2e-04 AU, which, given the spacecraft's distance from the Sun, corresponds to an error of only 0.02\%.

\begin{figure}[hbtp]
    \centering
    \includegraphics[width=3.25in]{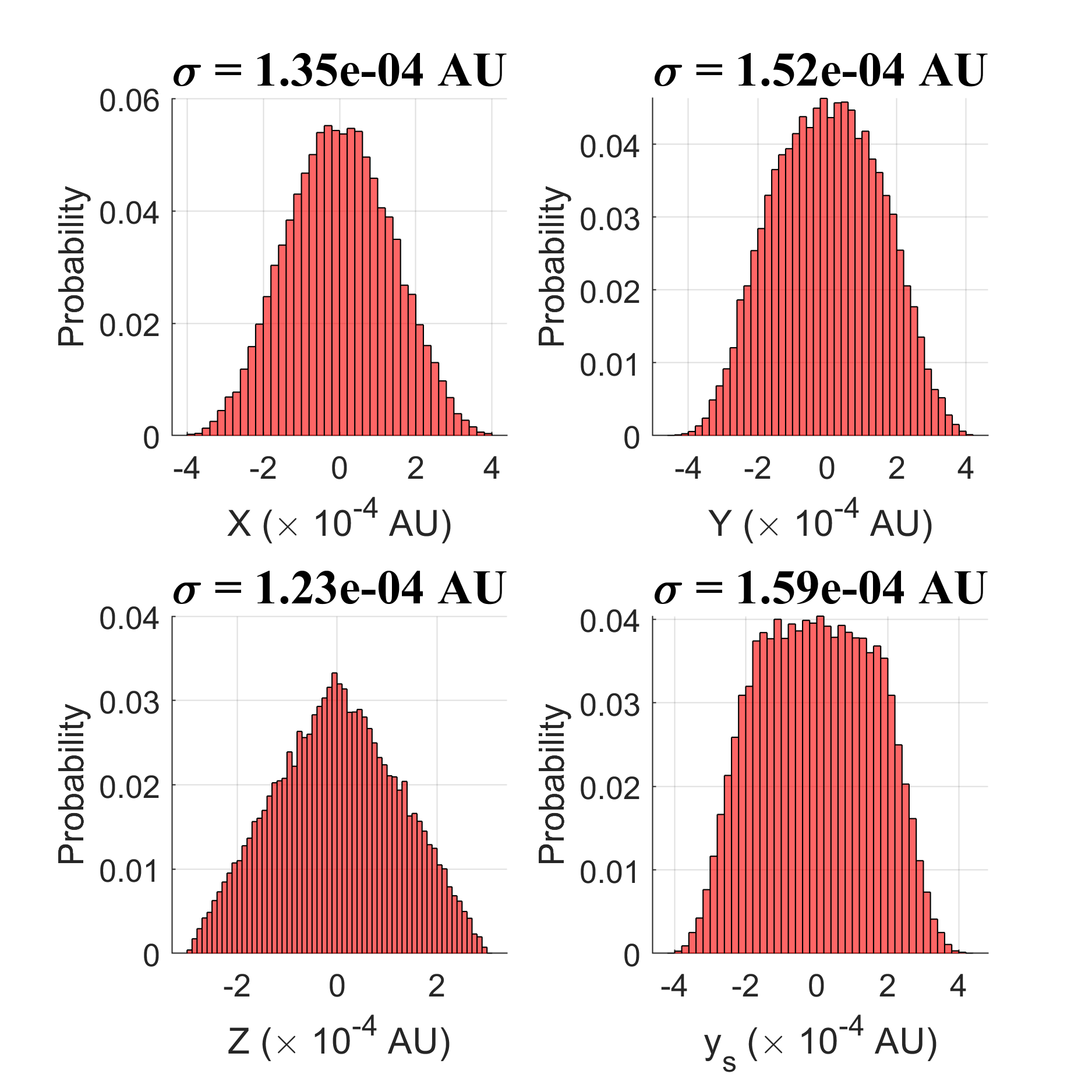}
    \caption{Probability histogram of the accuracies for each component of the spacecraft's inertial position and the distance in Case 1 by standard celestial triangulation when attitude is fully known.}
    \label{Fig:case1_pos2}
\end{figure}

To benchmark the achieved position accuracy, the same Monte Carlo uncertainty analysis is also carried out using standard two-line-of-sight celestial triangulation \cite{raymond2015interplanetary}, in which the inertial-frame LoS to $P_1$ and $P_2$ are used to triangulate the spacecraft position with the known ephemerides of the two bodies. For this baseline, the spacecraft attitude is assumed to be perfectly known so that the measured camera-frame LoS can be expressed in the inertial frame. Fig.~\ref{Fig:case1_pos2} illustrates the resulting position-error histograms for Case~1 obtained by standard triangulation. Compared with the proposed approach in Fig.~\ref{Fig:case1_pos}, the triangulation solution exhibits a slightly larger dispersion in the $x$ component, while the standard deviations of the other components, including the distance, are marginally smaller; nevertheless, the standard deviations remain within the same order of magnitude. In addition, any non-negligible attitude uncertainty is expected to directly degrade the triangulation accuracy, whereas the proposed method explicitly accounts for attitude within the process.

For further comparison, a zero-mean Gaussian probability density function (PDF) is reconstructed using the sample standard deviation. The empirical error distributions of the proposed method (Fig.~\ref{Fig:case1_pos}) and the standard celestial triangulation (Fig.~\ref{Fig:case1_pos2}) are approximated by their histogram PDFs. The Gaussian PDF-fit root mean squared error (RMSE) is then computed as the discrepancy between the empirical histogram PDF and the reconstructed zero-mean Gaussian PDF. The resulting RMSE values for the proposed method (Proposed) and standard celestial triangulation (Triangulation) are listed in Table~\ref{tab:RMSE}. Although the X component yields a larger RMSE for the proposed method, the remaining components show smaller RMSE compared to standard celestial triangulation. In particular, the distance component $y_s$ achieves an RMSE more than four times smaller than that of standard celestial triangulation, indicating that the proposed method produces error distributions that are more consistent with a zero-mean Gaussian model in this scenario.

\begin{table}[hbtp]
\centering
\caption{Gaussian PDF-fit RMSE (between the empirical histogram PDF and a zero-mean Gaussian PDF) for the proposed method and standard celestial triangulation.}
\label{tab:RMSE}
\begin{tabular}{l C{0.8in} C{0.8in}}
\hline
\textbf{Component} & \textbf{Proposed} & \textbf{Triangulation} \\

\hline
X      & 227.41 & 100.98 \\
Y      &  73.803 & 188.32 \\
Z      & 116.39 & 179.59 \\
$y_s$  &  71.871 & 305.85 \\
\hline
\end{tabular}
\end{table}

\begin{figure}[hbtp]
    \centering
    \includegraphics[width=3.25in]{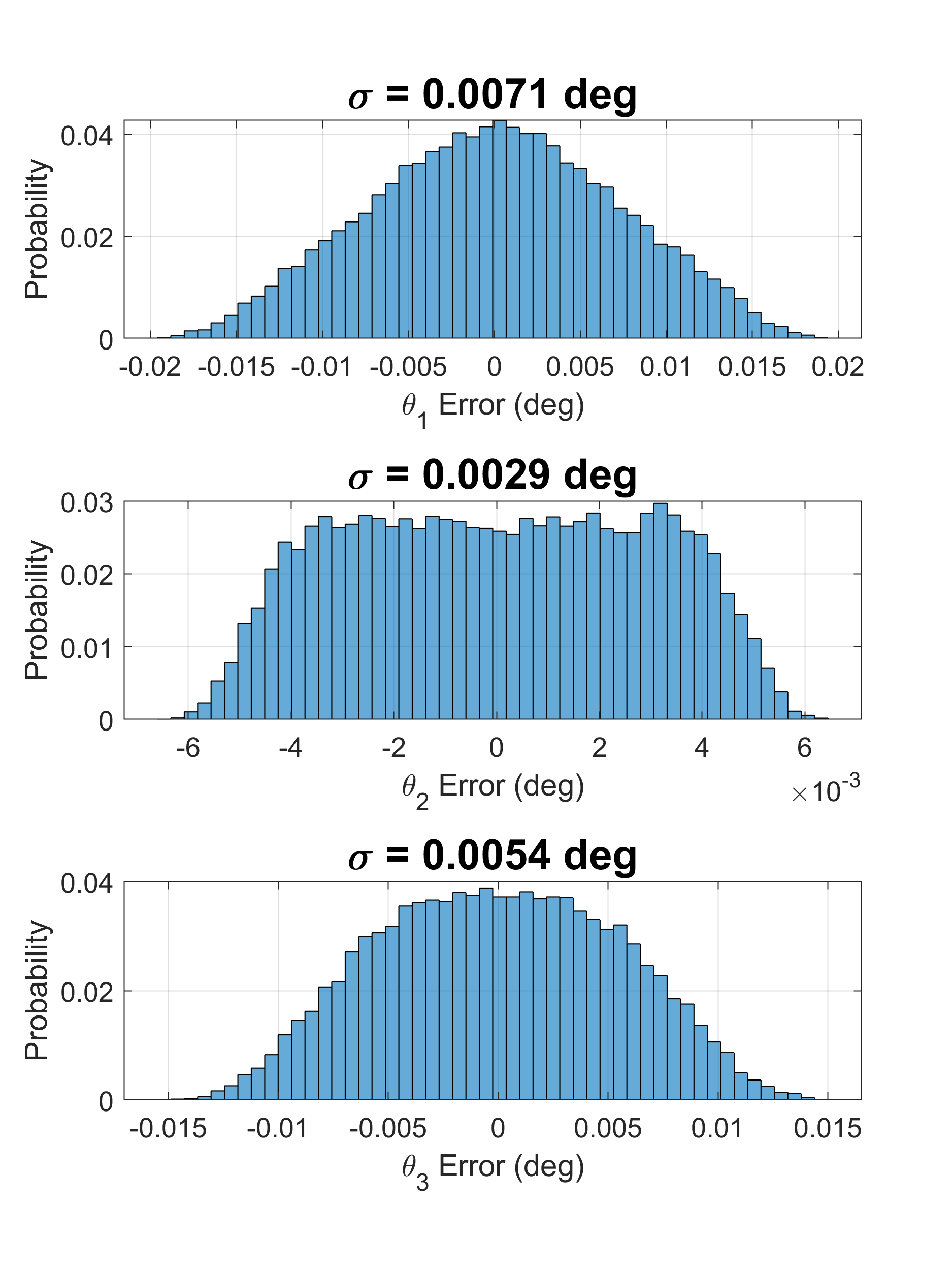}
    \caption{Probability histogram of the accuracies for each component of attitude in Case 1}
    \label{Fig:case1_att}
\end{figure}

Similarly, using the direction cosine matrix, the accuracy for each component of the spacecraft's attitude can be computed. The corresponding histogram is shown in Fig.~\ref{Fig:case1_att}. All errors are of the order of magnitude of $ 10^{-2}$ degree. The largest error occurs in the first rotational angle, with a standard deviation of 0.0071$^\circ$. If the centroiding uncertainty is reduced to below the pixel level, this accuracy can be further improved. Because standard triangulation is evaluated under the assumption of perfectly known attitude, it does not yield an attitude-determination accuracy.

\subsection{Case 2: \texorpdfstring{$\delta = \phi - \gamma$}{delta = phi - gamma}}

At the selected epoch, the Sun-centered position vectors for $P_1$ and $P_2$ are set to $\mathbf{r}_1=[-0.11, -1.492, 0.00253]^{T}$ AU and $\mathbf{r}_2=[-0.31238, 1.5685, 0.040625]^{T}$ AU for this illustrative case. In this case, the two position vectors, $\mathbf{r}_1$ and $\mathbf{r}_2$, are selected to provide a representative geometry.
The corresponding geometry is depicted in Fig.~\ref{Fig:case2}. Despite the unknown attitude, the spacecraft takes unit vector measurements of the Sun and the planets:

\begin{figure}[hbtp]
    \centering
    \includegraphics[width=3.25in]{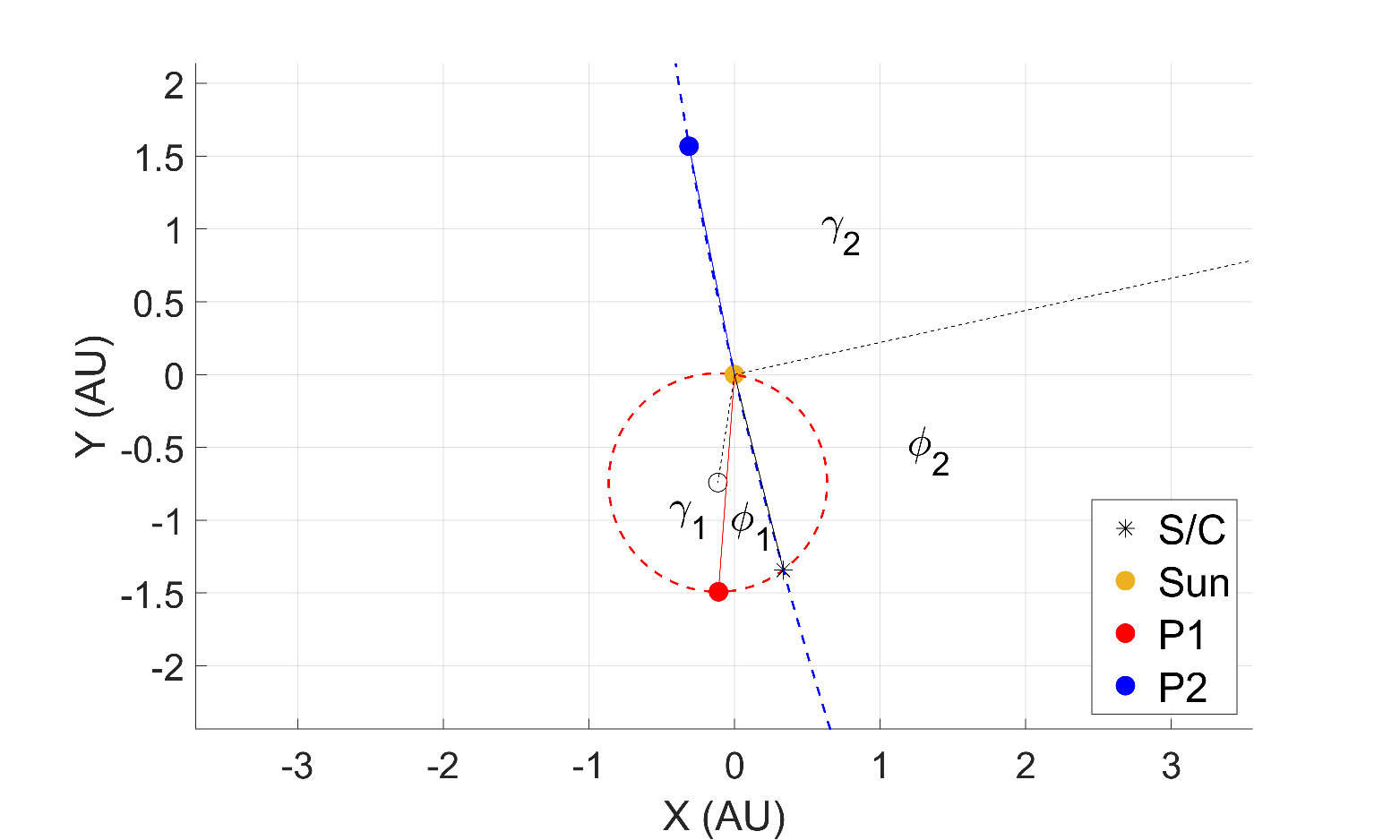}
    \caption{Geometry projected onto the XY plane for case 2}
    \label{Fig:case2}
\end{figure}

\[
\hat{\boldsymbol{\rho}}_0 =
\begin{bmatrix}
0.738 \\ -0.645 \\ -0.199
\end{bmatrix},
\quad
\hat{\boldsymbol{\rho}}_1 =
\begin{bmatrix}
0.523 \\ 0.510 \\ 0.683
\end{bmatrix},
\quad
\hat{\boldsymbol{\rho}}_2 =
\begin{bmatrix}
0.716 \\ -0.667 \\ -0.205
\end{bmatrix}
\]

From the unit vector measurements, $\cos \alpha_1 = -0.0789$ and $\cos \alpha_2 = 0.9995$ are derived using Eq.~\eqref{eq:alpha}. Substituting these values into Eq.~\eqref{eq:r1r2} results in circumcircle radii of $R_1 = 0.750 \,\text{AU}$ and $R_2 = 25.7 \,\text{AU}$. The corresponding $\gamma$ angles, obtained from Eq.~\eqref{eq:gamma1} and Eq.~\eqref{eq:gamma2}, are $\gamma_1 = 4.53^\circ$ and $\gamma_2 = 88.2^\circ$, respectively. Since the cosine of $\alpha_1$ is negative, the sign of $\gamma_1$, denoted $s_{\gamma 1}$, is also negative. The dot product of $\hat{n}_1$ and $\hat{n}_2$, as computed from the measurement in Eq.~\eqref{eq:nvec}, is 0.84102. The angle between these two vectors is $B = 32.8^\circ$. Therefore, the geometry is no longer nearly co-planar.

Once $y_s$ is determined, the corresponding $\phi$ angles are found to be $\phi_1 = 22.8^\circ$ and $\phi_2 = 88.5^\circ$. Given that $s_{\gamma 1}$ is negative, $s_{\phi 2}$ can take either a positive or negative value, resulting in two possible combinations. These combinations are:

\[
\begin{bmatrix}
s_{\phi 1}, s_{\gamma 1}, s_{\phi 2}, s_{\gamma 2}
\end{bmatrix}
 = 
\begin{bmatrix}
    +1, -1, -1, +1 \\
    +1, -1, +1, +1
\end{bmatrix},
\quad
\delta_2
 = 
\begin{bmatrix}
      -0.2414^\circ\\
       176.67^\circ
\end{bmatrix},
\quad
D(s_{\phi 1}, s_{\gamma 1}, s_{\phi 2}, s_{\gamma 2})
 = 
\begin{bmatrix}
      -9.1627 \\
      0
\end{bmatrix}
\]

\noindent
Here, the determinant becomes zero when $s_{\phi 2}$ is positive, which indicates the correct sign.

\begin{figure}[hbtp]
    \centering
    \includegraphics[width=\textwidth]{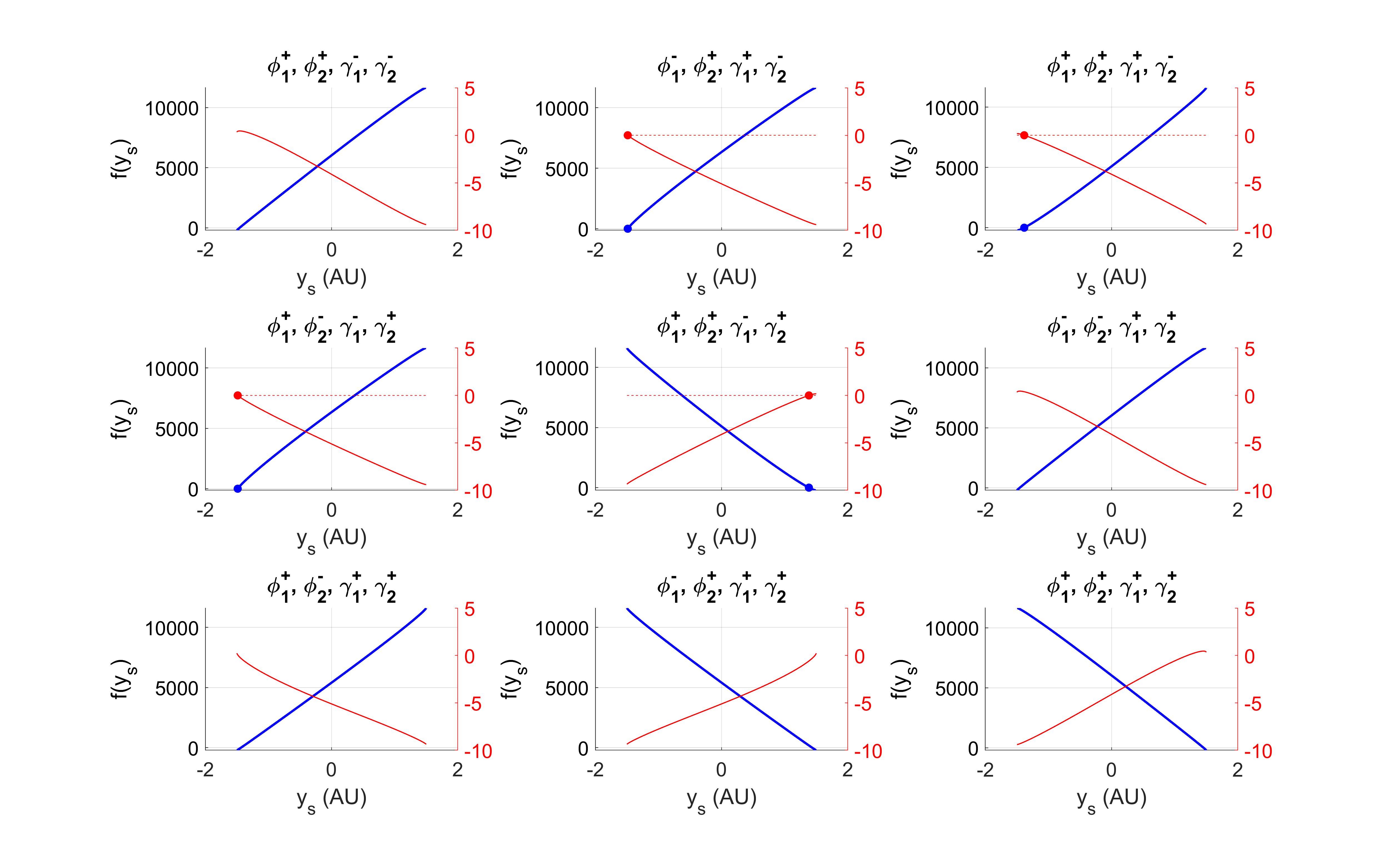}
    \caption{$y_s$ profiles for different sign combinations in Case 2, where superscripts in the titles denote the sign of each angle.}
    \label{Fig:case2_ys}
\end{figure}

Fig.~\ref{Fig:case2_ys} shows the $y_s$ profile for different sign combinations in Case 2, where superscripts in the titles denote the sign of each angle. Although the domain for $y_s$ is chosen from -6 AU to 6 AU, the figure displays values between approximately -1.5 AU and 1.5 AU. When $y_s$ exceeds this range, the geometry becomes infeasible, as $\phi$ becomes an imaginary number, according to Eq.~\eqref{eq:phi}. While the red and blue curves both approach zero in three cases, their corresponding $y_s$ solutions are negative. Hence, a unique solution exists in this case as well.

With the computed $y_s$, the inertial position of the spacecraft is computed.
\[
\textbf{r}^{I+}_{SC/S} = 
\begin{bmatrix}
    0.32538 \\ -1.3417 \\ -0.091693
\end{bmatrix} \text{AU},
\qquad
\textbf{r}^{I-}_{SC/S} = 
\begin{bmatrix}
    0.3356 \\ -1.3423 \\ 0.00939
\end{bmatrix} \text{AU}
\]

\noindent
In this case, the angle between the two planes, denoted as $B$, is $32.8^\circ$. As a result, greater differences are observed than Case 1 in both inertial positions. Similarly, this is reflected in the attitude, as indicated by the direction cosine matrices.

\[
DCM^{B+}_{I} = 
\begin{bmatrix}
     -0.80169, \quad 0.56704 , \quad -0.18911\\
     -0.40581, \quad -0.74859, \quad -0.52434\\
     -0.43889, \quad -0.34361, \quad 0.83024
\end{bmatrix},
\qquad
DCM^{B-}_{I} = 
\begin{bmatrix}
     -0.7392 , \quad 0.57322 , \quad -0.35355 \\
     -0.28033, \quad -0.7392 , \quad -0.61237 \\
     -0.61237, \quad -0.35355, \quad 0.70711
\end{bmatrix}
\]

\begin{figure}[hbtp]
    \centering
    \includegraphics[width=3.25in
]{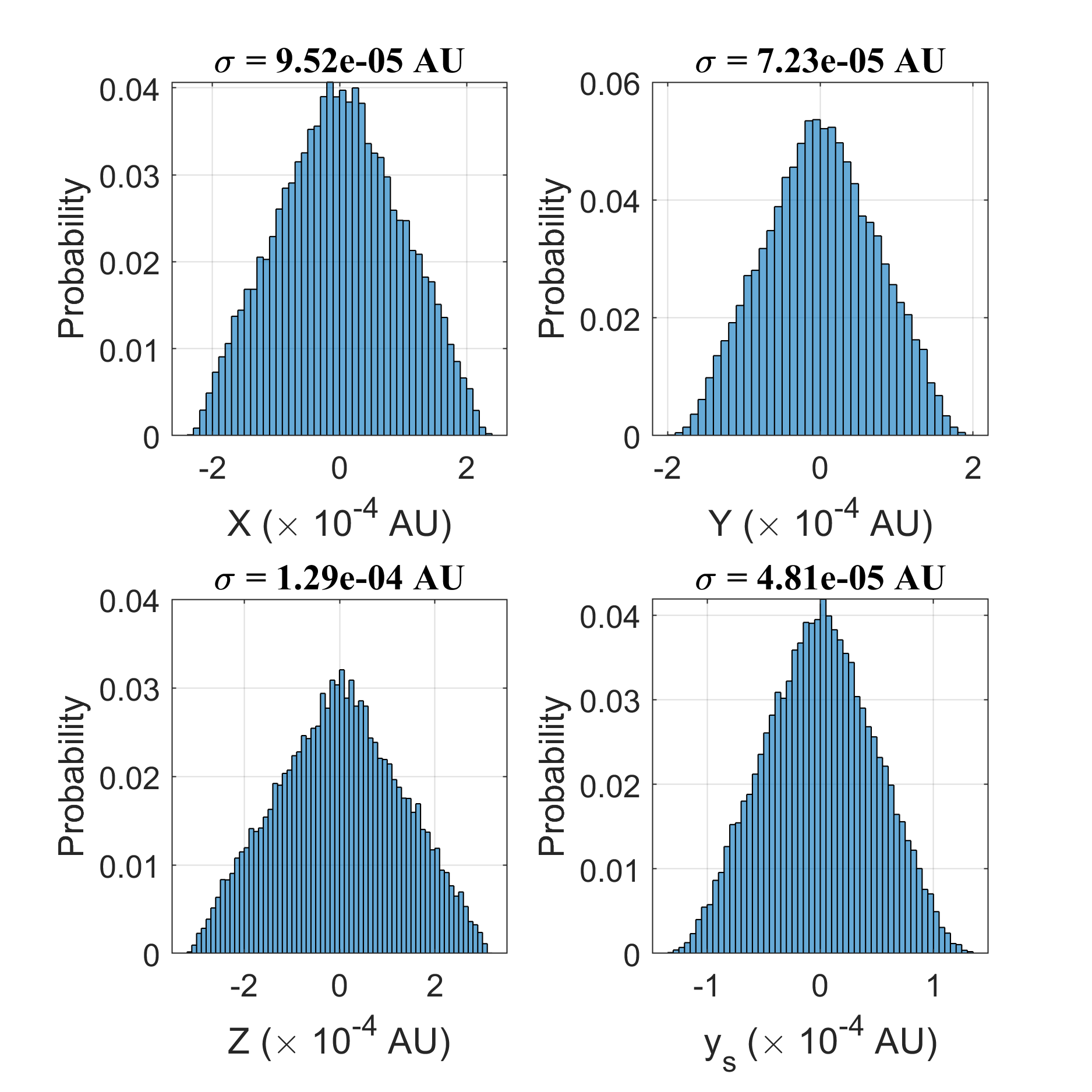}
    \caption{Probability histogram of the accuracies for each component of the spacecraft's inertial position and the distance in Case 2}
    \label{Fig:case2_pos}
\end{figure}

Considering the measurement uncertainties incorporated for $P_1$ and $P_2$, Fig.~\ref{Fig:case2_pos} presents the histogram of the accuracies for each component of the spacecraft's inertial position and distance in Case 2. Interestingly, the standard deviation for each of the $x$, $y$, and $z$ components exceeds 7e-05 AU, while the standard deviation for the distance is comparatively smaller, approximately 5e-05 AU. In comparison to Case 1, the distance error in Case 2 is smaller, as the selected two celestial bodies are relatively closer than in Case 1.

\begin{figure}[hbtp]
    \centering
    \includegraphics[width=3.25in
]{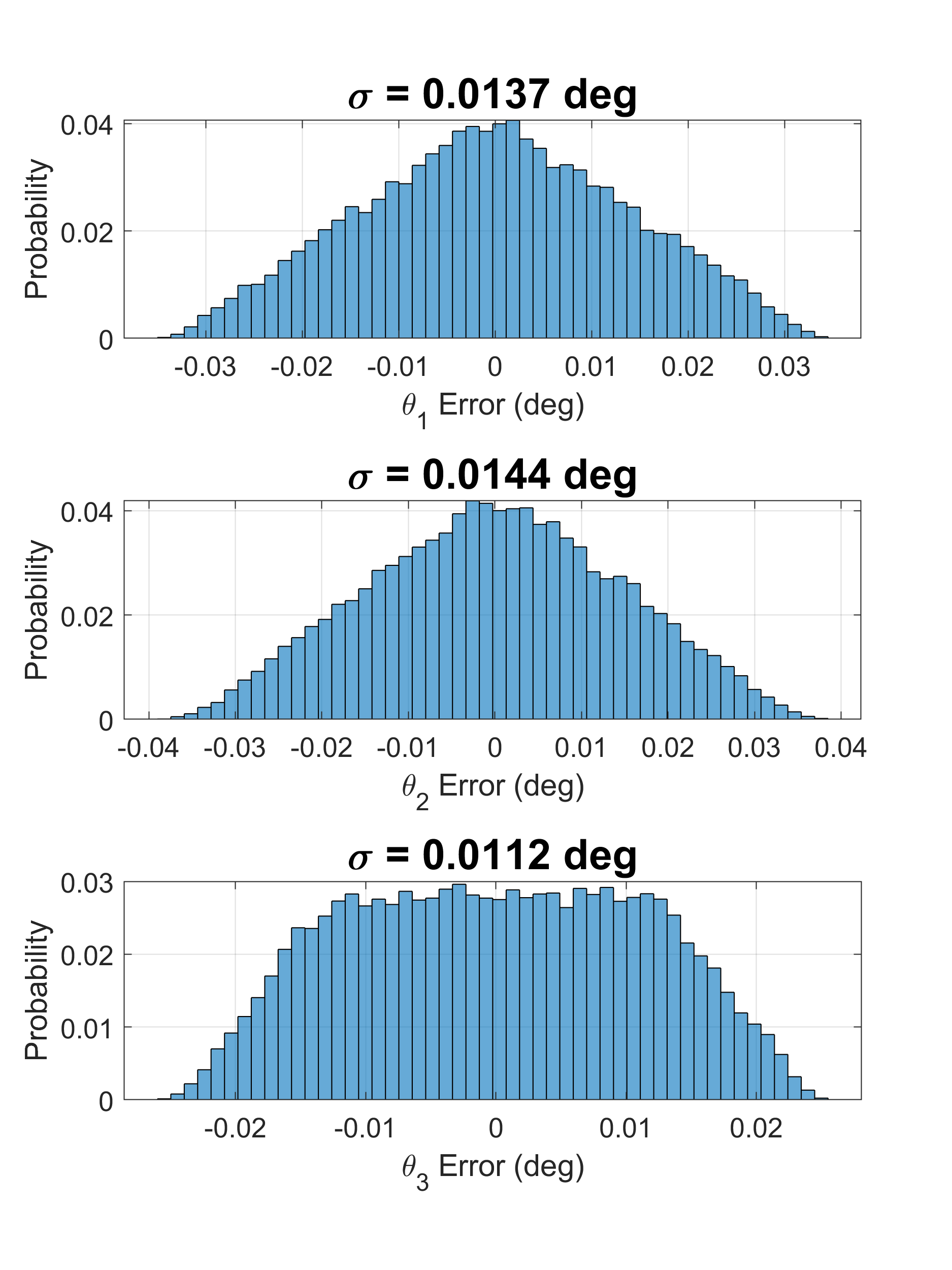}
    \caption{Probability histogram of the accuracies for each component of attitude in Case 2}
    \label{Fig:case2_att}
\end{figure}

Lastly, Fig.~\ref{Fig:case2_att} shows the histogram of the accuracies for each component of attitude in Case 2. In this case, since the two bodies are closer than in Case 1, the attitude error is, however, larger.

\subsection{Case 3: \texorpdfstring{$\delta = -\phi + \gamma$}{delta = - phi + gamma}}

\begin{figure}[hbtp]
    \centering
    \includegraphics[width=3.25in
]{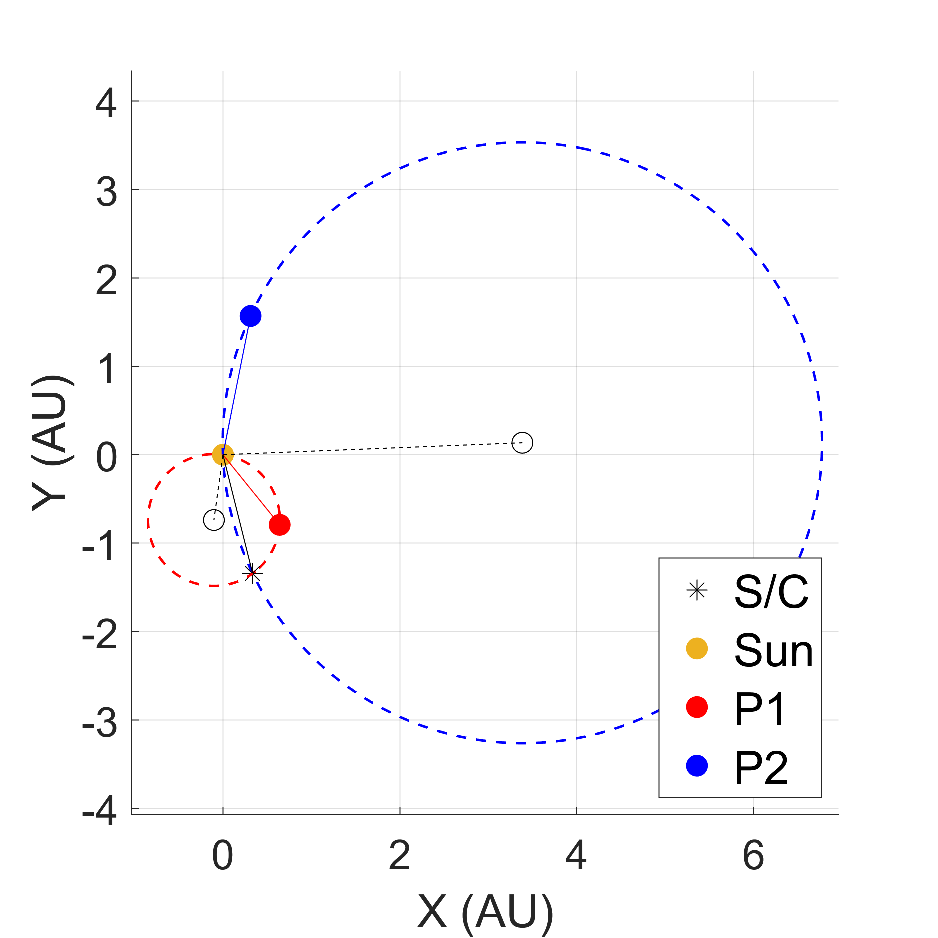}
    \vfill
    \includegraphics[width=3.25in
]{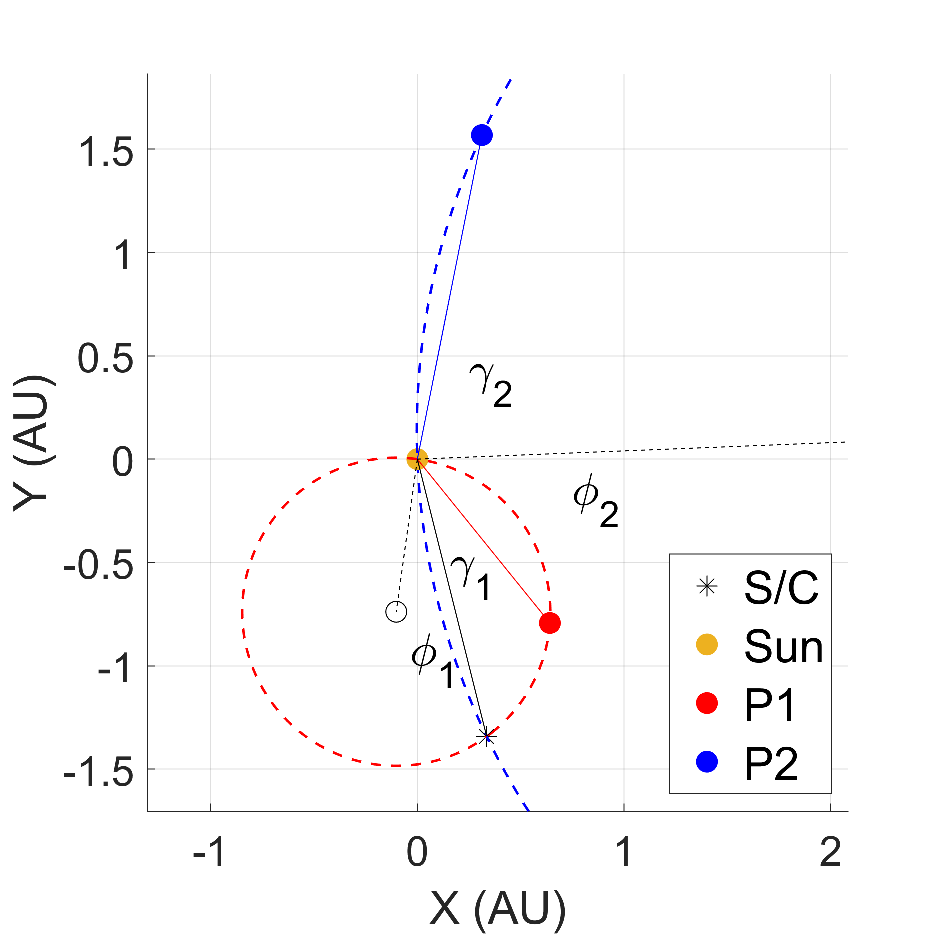}
    \caption{Geometry projected onto the XY plane for Case 3: $\delta_1 = - \phi_1 + \gamma_1$. Full view (top) and zoomed-in view (bottom)}
    \label{Fig:case3}
\end{figure}

In Case~3, the uncertainty analysis is omitted since the results are similar to those of the previous cases. 
At the selected epoch, the Sun-centered position vectors for $P_1$ and $P_2$ are set to $\mathbf{r}_1=[0.64151, -0.793, 0.00021419]^{T}$ AU and $\mathbf{r}_2=[0.31238, 1.5685, 0.040625]^{T}$ AU for this illustrative case. In this case, the two position vectors, $\mathbf{r}_1$ and $\mathbf{r}_2$, are selected to provide a representative geometry.
The geometric configuration is illustrated in Fig.~\ref{Fig:case3}. Although the spacecraft’s attitude is not known, the three unit vectors are measured from the spacecraft.

\[
\hat{\boldsymbol{\rho}}_0 =
\begin{bmatrix}
0.738 \\ -0.645 \\ -0.199
\end{bmatrix},
\quad
\hat{\boldsymbol{\rho}}_1 =
\begin{bmatrix}
0.146 \\ -0.773 \\ -0.617
\end{bmatrix},
\quad
\hat{\boldsymbol{\rho}}_2 =
\begin{bmatrix}
0.575 \\ -0.743 \\ -0.341
\end{bmatrix}
\]

From the unit vector observations, the values $\cos \alpha_1 = 0.7230$ and $\cos \alpha_2 = 0.972$ are obtained, which yield circumcircle radii of 
$R_1 = 0.746 \,\text{AU}$ and $R_2 = 3.40 \,\text{AU}$. The corresponding angles are calculated as $\gamma_1 = 46.8^{\circ}$ and $\gamma_2 = 76.3^{\circ}$. Because both $\cos \alpha_i$ are positive, $s_{\gamma i}$, are also positive. Furthermore, the dot product of $\hat{n}_1$ and $\hat{n}_2$ is found to be $-0.996$, which corresponds to an angle of $B = 175^{\circ}$.

After obtaining $y_s$, the corresponding angles are calculated as $\phi_1 = 21.9^{\circ}$ and $\phi_2 = 78.2^{\circ}$. 
Since both $s_{\gamma i}$ are positive, $s_{\phi i}$ can be either positive or negative, leading to four possible sign combinations. These are given by.

\[
\begin{bmatrix}
s_{\phi 1}, s_{\gamma 1}, s_{\phi 2}, s_{\gamma 2}
\end{bmatrix}
 = 
\begin{bmatrix}
    -1, +1, -1,+1 \\
    +1, +1, -1,+1 \\
    -1, +1, +1,+1 \\ 
    +1, +1, +1, +1
\end{bmatrix},
\quad
\begin{bmatrix}
\delta_1, \delta_2
\end{bmatrix}
 = 
\begin{bmatrix}
    24.9^\circ,\quad -1.87^\circ\\
    68.8^\circ,\quad -1.87^\circ\\
    24.9^\circ,\quad 155^\circ\\
    68.8^\circ,\quad 155^\circ
\end{bmatrix},
\quad
D(s_{\phi 1}, s_{\gamma 1}, s_{\phi 2}, s_{\gamma 2})
 = 
\begin{bmatrix}
      -4.9999 \\
      -3.1697 \\
      0       \\
      -2.3167
\end{bmatrix}
\]

\noindent
In this case, the determinant goes to zero for the third combination, indicating the correct sign.

\begin{figure}[hbtp]
    \centering
    \includegraphics[width=\textwidth]{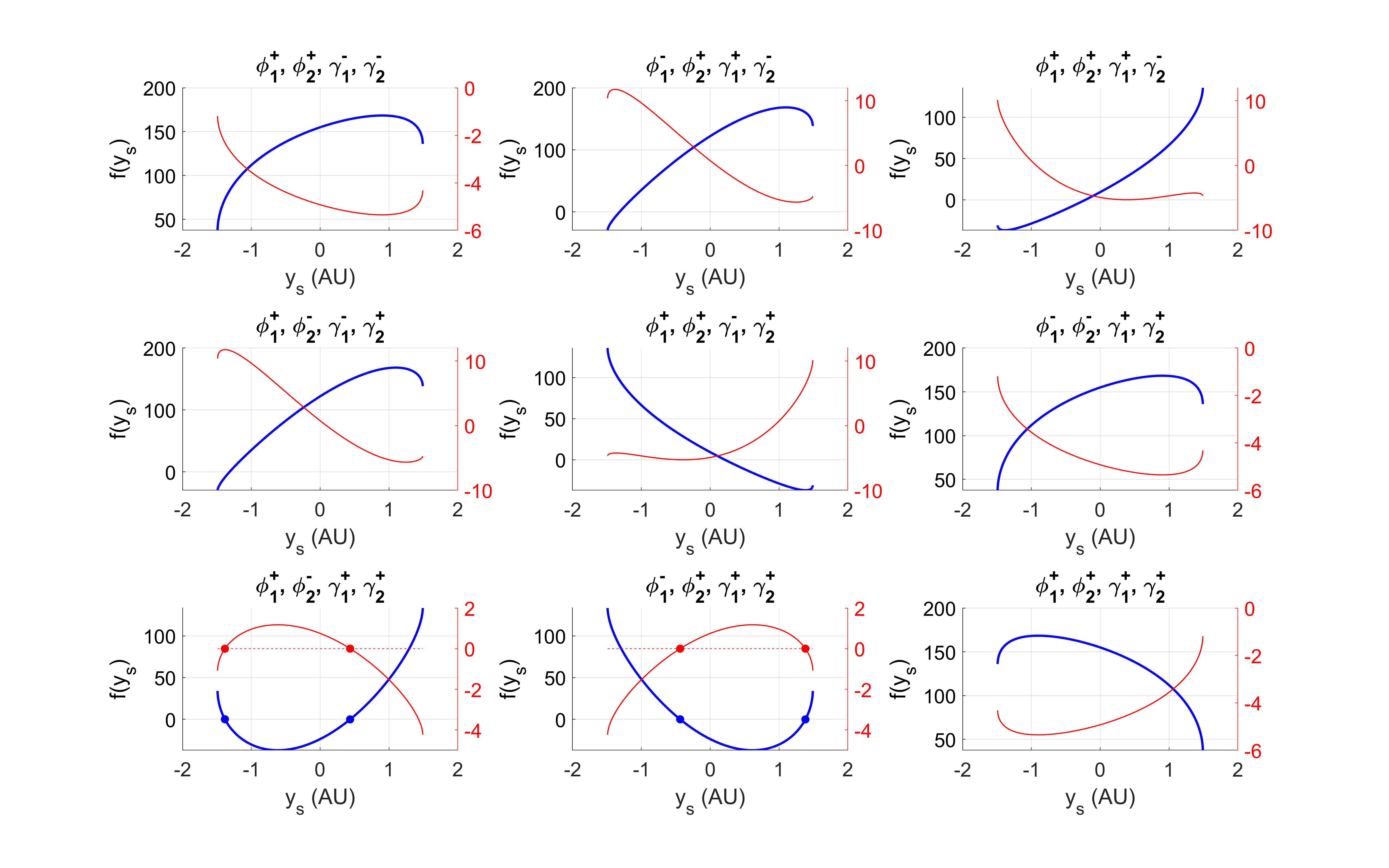}
    \caption{$y_s$ profiles for different sign combinations in Case 3, where superscripts in the titles denote the sign of each angle.}
    \label{Fig:case3_ys}
\end{figure}

Fig.~\ref{Fig:case3_ys} illustrates the $y_s$ profile for the different sign combinations considered in Case 3. Although the search domain for $y_s$ is set from $-6$ AU to $6$ AU, the figure only displays the region between approximately $-1.5$ AU and $1.5$ AU. Beyond this interval, the geometry becomes invalid, for instance, when $\phi$ takes on an imaginary value. 
Unlike Cases 1 and 2, this case shows two positive solutions for $y_s$ whenever either $s_{\phi 1}$ or $s_{\phi 2}$ is negative. In the geometry, the correct sign corresponds to a negative $\phi_1$. Nevertheless, during the root-finding process, the algorithm may converge to $y_s = 0.43593$ AU depending on the initial guess. The two roots can be readily distinguished, as their values differ substantially when compared with the predicted distance from the orbit determination process.

Furthermore, once a solution for $y_s$ is selected and one of the associated position vectors is used, the actual sign combination may change due to the altered geometry. For instance, with the solution $\mathbf{r}_{sc/S} = [0.15705,\, 0.40617,\, 0.01994]^T \,\text{AU}$ corresponding to $y_s = 0.43593$ AU, the correct configuration requires only a negative sign for $\phi_2$. If the same geometry is maintained but a new spacecraft position vector is considered, then the corresponding sign combination shifts, requiring a negative sign only for $\gamma_2$.

With the computed $y_s$, the inertial position of the spacecraft is computed.
\[
\textbf{r}^{I+}_{SC/S} = 
\begin{bmatrix}
    0.3356 \\ -1.3423 \\ 0.00939
\end{bmatrix} \text{AU},
\qquad
\textbf{r}^{I-}_{SC/S} = 
\begin{bmatrix}
    0.33708 \\ -1.3411 \\ -0.047556
\end{bmatrix} \text{AU}
\]

\noindent
In this case, the angle between the two planes is $B = 175^{\circ}$. 
Consequently, the differences in the inertial positions are smaller than those in Case~2. This behavior is likewise reflected in the attitude, as shown by the direction cosine matrices.

\[
DCM^{B+}_{I} = 
\begin{bmatrix}
     -0.7392 , \quad 0.57322 , \quad -0.35355 \\
     -0.28033, \quad -0.7392 , \quad -0.61237 \\
     -0.61237, \quad -0.35355, \quad 0.70711
\end{bmatrix},
\qquad
DCM^{B-}_{I} = 
\begin{bmatrix}
     -0.67798, \quad0.58336 , \quad-0.44725\\
     -0.18709, \quad-0.72535, \quad-0.66247\\
     -0.71087, \quad-0.36546, \quad0.60091
\end{bmatrix}
\]





\section{Conclusions}
This paper presented an analytic deep-space navigation and attitude determination algorithm using angles-only measurements. A solution strategy is proposed to resolve sign-ambiguity issues, enabling the determination of both the spacecraft’s inertial position and attitude. Uncertainty analysis is conducted for this new method. This computationally efficient algorithm is suitable for real-time on-board implementation. This method does not require prior knowledge of the spacecraft’s attitude, reducing reliance on star trackers for attitude determination. 
A coarse initial guess of $y_s$ is required for root-finding and additional information (coarse prior geometry or multiple measurements) to resolve the sign ambiguity in Eq.~\ref{eq:r_base}.

\section*{Acknowledgments}
\noindent This paper is based upon work supported by NASA Award Number 80NSSC24M0110. We would like to acknowledge valuable discussions with Christian Ghiugan and Kellen Martin from Iowa State University. The first author extends gratitude to the Korean Ministry of Education for their financial support throughout this research as a participant in the Korean Government Scholarship Program for Study Overseas. An AI tool, ChatGPT, was used solely to assist with grammar and language editing of the manuscript.

\bibliography{sample}

\end{document}